\documentclass[12pt]{article}
\pdfoutput=1
\usepackage[top=30truemm,bottom=30truemm,left=25truemm,right=25truemm]{geometry}
\usepackage{authblk}
\usepackage{amsthm}
\usepackage{amsmath,amssymb,bm,mathtools}
\usepackage{cite}
\usepackage[]{hyperref}
\hypersetup{colorlinks,linkcolor={blue},citecolor={blue},urlcolor={blue}}  
\usepackage[titletoc]{appendix}
\usepackage{url}
\usepackage{graphicx,color}
\usepackage{braket}
\usepackage{qcircuit}
\usepackage{here}
\usepackage{mathrsfs}
\usepackage{subcaption}
\usepackage{geometry}
\usepackage{titlesec}

\titleformat*{\section}{\large\bfseries}

\newtheorem*{definition*}{Definition}
\newtheorem*{assumption*}{Assumption}

\def\sinh{{\mathrm{sinh}}}
\def\cosh{{\mathrm{cosh}}}
\def\tanh{{\mathrm{tanh}}}

\def\m{{\mu}}

\def\CO{{\cal O}}

\def\be{\begin{equation}}
\def\ee{\end{equation}}
\def\ba{\begin{eqnarray}}
\def\ea{\end{eqnarray}}

\numberwithin{equation}{section}

\usepackage{setspace} 

\AtBeginDocument{%
  {\footnotesize\global\footnotesep=0.8\baselineskip}%
}

\definecolor{cardinal}{rgb}{0.6,0,0}
\definecolor{darkgreen}{rgb}{0,0.4,0}
\definecolor{golden}{rgb}{0.92, 0.7, 0}
\definecolor{midnight}{rgb}{0, 0, 0.5}
\definecolor{darkblue}{rgb}{0, 0, 0.7}
\definecolor{purple}{rgb}{0.5, 0, 0.5}

\begin{document}

\begin{titlepage}
\thispagestyle{empty}

\begin{flushright}
\end{flushright}

\bigskip

\begin{center}
\resizebox{\linewidth}{!}{%
  \Large\bfseries
  de Sitter holography from a complex conjugate pair of CFTs%
}
\vskip 1cm


{\bf Zixia Wei }
\vspace{0.5cm}


{\it
Society of Fellows,
Harvard University, Cambridge, MA 02138, USA
}\\[1.5mm]

\vspace{0.3cm}


\medskip

\end{center}

\begin{abstract}

We show that dS holography with a standard quantum mechanical interpretation arises from a complex conjugate pair of nonunitary CFTs. The key observation is that a unitary CFT with complex conjugate relevant couplings on the two sides of a Euclidean time reflection prepares a standard quantum state, while its IR is described by such a pair. Holographically, we focus on a pair dual to complex conjugate critical points of a scalar potential where the geometry is close to dS. We study the 2D interface CFT joining the pair and find that, when the pair is close to its collision, it is dual to a universe with a slow-roll inflation of $N\simeq2\pi/|{\rm Im}\,\Delta|$ $e$-folds, where $\Delta$ is the dimension of the operator dual to the scalar field. We also construct complex wormholes connecting the pair, and propose how to accommodate the resulting universes in the Hilbert space of a generic quantum mechanical system. The pair lives at complex asymptotic infinities instead of the future infinity, while the limit where it collides explains why the usual dS/CFT works in certain regimes.
\end{abstract}
\medskip

\end{titlepage}

\newpage
\setcounter{page}{1}
{
  \hypersetup{linkcolor=black}
  \tableofcontents
}


\section{Introduction}
\label{sec:intro}

The AdS/CFT correspondence \cite{Maldacena97,GKP98,Witten98} has played a central role in our understanding of quantum gravity in anti-de Sitter (AdS) spacetime. An important feature of this correspondence is that it formulates AdS quantum gravity as a unitary conformal field theory (CFT) living on the AdS asymptotic boundary, which is an ordinary quantum mechanical system with a standard Hilbert space and a canonical time evolution. On the other hand, our own universe is close to de Sitter (dS) spacetime rather than AdS, both during the inflation \cite{Starobinsky80,Guth80,Sato81} and at present \cite{Riess98,Perlmutter98}. Therefore, it is important to find a similar formulation for dS. A widely explored proposal in this direction is the dS/CFT correspondence \cite{Strominger01,Maldacena02}, in which a CFT living at the future infinity of dS spacetime is proposed to be dual to the gravity inside. 
Although its mathematical structure is similar to that of AdS/CFT, the CFT appearing here turns out to be nonunitary. As a result, it is not clear in which Hilbert space the universe is described as a quantum state, and under which Hamiltonian it evolves unitarily in this framework. See also \cite{AKST04,Susskind21,NV23} for other approaches to dS holography, where a holographic screen is placed inside a dS spacetime, which makes the mathematical structure very different from AdS/CFT. 

\begin{figure}[t]
    \centering
    \includegraphics[width=0.96\textwidth]{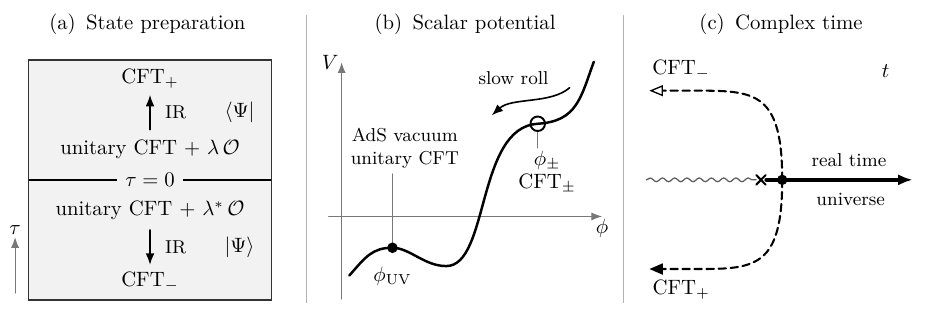}
    \caption{Sketch of the main idea. (a) shows a unitary CFT deformed by a relevant operator $\mathcal{O}$, with complex conjugate couplings on the two sides. The path integral over $\tau<0$ prepares a standard quantum state $\ket{\Psi}$. The two sides are described by the complex conjugate pair CFT$_\pm$ at long distances. (b) On the gravity side, the unitary CFT is dual to an AdS vacuum, and CFT$_\pm$ are dual to a complex conjugate pair of critical points $\phi_\pm$, which lie near an inflection point of the potential with a positive value. (c) The gravity dual is defined on the dashed contour in the complex plane of a time coordinate $t$.}
    \label{fig:overview}
\end{figure}

In this paper, we show that dS holography with a standard quantum mechanical interpretation naturally arises from a complex conjugate pair of CFTs organized in a time-reflection symmetric way. 
The key starting point is a simple purely field theoretic fact. Let us start from a unitary CFT defined on a Euclidean manifold, and deform it by a relevant operator $\mathcal{O}$ with a complex coupling $\lambda$ on one side of a time-reflection symmetric slice, and with $\lambda^*$ on the other side, as sketched in figure~\ref{fig:overview}. 
In this case, each of the two sides is no longer a unitary QFT by itself, but the whole configuration is invariant under the time reflection accompanied by complex conjugation, which is nothing but the symmetry of a path integral computing the norm of a state. Therefore, the Euclidean path integral over one side prepares a standard quantum state $\ket{\Psi}$ in the Hilbert space of the original unitary CFT, which evolves unitarily under its Hamiltonian. On the other hand, at long distances, the deformed parts on the two sides are described by the infrared (IR) fixed points of the two deformations under the renormalization group (RG) flow. 
They are nonunitary CFTs with complex CFT data, i.e. complex CFTs \cite{GRZ18,GRZ18-2}. Besides, their CFT data are complex conjugate to each other. We denote them as CFT$_+$ and CFT$_-$. In other words, although neither CFT$_+$ nor CFT$_-$ describes an ordinary quantum system in its own right, the pair does so once the two are combined in a time-reflection symmetric way.

It turns out that such pairs naturally appear in holography. For example, let us consider Einstein gravity coupled to scalar fields. As is well known, a real critical point of the scalar potential with a negative value gives an AdS vacuum, which is dual to a unitary holographic CFT. 
It is essential to notice that a generic potential also has critical points at complex values of the scalar fields, whose potential energies are also complex. Such critical points always appear in complex conjugate pairs and naturally correspond to complex CFTs. The holography for such critical points close to the AdS vacua has been studied in \cite{FHMS19,CG26}. 

In this paper, we focus on the pairs whose potential energy has a positive real part and a small imaginary part, such that the geometry at each of them is complex but close to dS. The reason why we do not consider critical points with real and positive potential value turns out to be technical, and we will explain it in the main text. Such a complex conjugate pair of critical points appears near an inflection point of the potential with a positive value. See figure~\ref{fig:overview} for a sketch. In particular, in the case where the gravity is in 3D, the corresponding 2D CFT$_\pm$ have central charge $c_\pm\simeq\pm3i\ell/2G_N$, which are identical to the two central charges appearing in dS$_3$/CFT$_2$ \cite{Maldacena02,HNTT21}. We will show that such a pair can be reached by holographic RG flows departing from an AdS vacuum, which are triggered by complex conjugate relevant couplings. This gives a holographic realization of the key field theoretic fact above. This feature allows us to use the standard AdS/CFT dictionary \cite{GKP98,Witten98} to study such setups. 

Let us also comment on another motivation for considering such a pair. It was recently found in \cite{HJW26} that a dS$_2$ end-of-the-world brane inside a one-sided AdS$_3$ black hole is dual to a unitary CFT$_2$ with complex conjugate nonunitary boundary conditions imposed in a time-reflection symmetric way. Zooming in on the edges of the two sides, this suggests that dS$_2$ gravity is dual to a complex conjugate pair of 1D CFTs, which differs from the usual dS/CFT in two respects. First, the two 1D CFTs live at two complex asymptotic infinities of dS$_2$ rather than at its future infinity. Second, the two branches of complex CFT data, e.g. the two signs of the central charge above, between which one usually chooses by convention, are carried by two different CFTs. In \cite{HJW26}, the two branches are split by the interaction with the unitary CFT$_2$. In this paper, the scalar field plays this role.

Given such a complex CFT$_\pm$ pair where each of them corresponds to a complex critical point close to dS, we study holography associated to setups where they are paired in a time-reflection symmetric way. First of all, we study the interface CFT joining CFT$_+$ and CFT$_-$ along a line, and construct its gravity dual in 3D Einstein-scalar gravity. When the pair of critical points is close to its collision, it turns out that the solution can be obtained analytically for a general potential. It is a complex solution defined on a contour in the complex plane of a time coordinate $t$, whose two ends reach CFT$_+$ and CFT$_-$, as sketched in figure~\ref{fig:overview}. The complex solution is symmetric under the reflection accompanied by complex conjugation, so that it admits a real Lorentzian continuation, which is dual to the CFT state $\ket{\Psi}$. We will see that this Lorentzian geometry starts from a big bang and undergoes a slow-roll inflation with
\begin{align}
    N_{\rm slow}\simeq\frac{2\pi}{|\operatorname{Im}\Delta_\pm|}
\end{align}
$e$-folds, where $\Delta_\pm$ is the scaling dimension of the operator dual to the scalar field in CFT$_\pm$. This inflation occurs because the CFT$\pm$ pair is close to the inflection point of the scalar potential, and it becomes longer as the pair gets closer to its collision. Slow-roll inflation happening at the vicinity of an inflection point \cite{HRR84,BDKMS07,KP07,BDKM07} is known to have a fine-tuning problem, since the inflaton needs to enter the region with a fine-tuned velocity. Interestingly, this is automatic in our setup, since the initial condition is determined by the pair CFT$_\pm$ living at complex asymptotic infinities. In this sense, the slow-roll inflation here is derived rather than engineered. On the other hand, the evolution after the inflation depends on the details of the potential. We present numerical solutions for two explicit potentials, where the universe either ends up in a big crunch or keeps expanding as a dS universe with a smaller cosmological constant.

We then consider 2D CFT$_+$ and CFT$_-$ defined on two disconnected closed surfaces, and construct 3D complex wormhole solutions interpolating between them. We will see that such wormholes exist for hyperbolic surfaces and for the sphere, while they do not exist for flat tori unless the potential is fine-tuned. Their Lorentzian continuations are closed universes which undergo the a similar slow-roll inflation. 

An important lesson from these solutions is that CFT$_\pm$ live at complex asymptotic infinities, rather than at the future infinity of the Lorentzian universe as in the usual dS/CFT. In fact, the Lorentzian universe may not even have a future infinity, e.g. when it ends up in a big crunch. However, in the limit where CFT$_\pm$ collides, the bulk theory becomes pure dS gravity, and it looks as if both CFT$_+$ and CFT$_-$ lived at a spacelike asymptotic infinity of dS. This explains why the usual dS/CFT works when the bulk is treated as an effective field theory on a fixed dS background, and why complex conjugate pairs of CFT data appear there \cite{dPGK21,CEM25}. 

Finally, we explain how to accommodate these universes in the Hilbert space of a generic quantum mechanical system. The idea is to couple the pair CFT$_\pm$ to such a system, e.g. a unitary CFT, in a time-reflection symmetric way. Thanks to this symmetry, the pair prepares a quantum state in its Hilbert space, which evolves unitarily under its Hamiltonian. Moreover, the coupling can amplify the wormholes and make them dominate over the disconnected solutions. This construction can be regarded as a generalization of the cosmologies obtained from Euclidean AdS wormholes \cite{CGM20,vR20,ASSR22}, and it includes the dS$_2$ universe monitored through an AdS$_3$ window \cite{HJW26} as an example. Since the cosmology originates from the pair regardless of which quantum mechanical system we choose, we would like to call the pair CFT$_\pm$ the seed of the universe.

Throughout the main text, we will work on the case where gravity is 3D. Generalizations to higher dimensions are straightforward and recorded in the appendix. 
The rest of this paper is organized as follows. In section~\ref{sec:complexcp}, we study the complex critical points in Einstein-scalar gravity and explain the holographic dictionary associated with them. We write down the nearly dS complex critical points of our interest, and see that they can be IR fixed point of a unitary UV CFT dual to AdS gravity under a holographic RG flow. 
In section~\ref{sec:interface_holo}, we study the holography of the interface CFT joining CFT$_+$ and CFT$_-$, construct its complex gravity dual, and see how a slow-roll inflating universe arises from its Lorentzian continuation. In section~\ref{sec:wormholes}, we construct the wormholes interpolating between CFT$_+$ and CFT$_-$, and discuss the pure dS limit and global dS. 
Then in section~\ref{sec:seed}, we discuss how to encode a universe dual to CFT$\pm$ pair into the Hilbert space of ordinary quantum mechanical systems, by coupling them together. 
In section~\ref{sec:discussion}, we summarize the results and discuss future directions. An explicit example of the holographic RG flows is presented in appendix~\ref{app:flows}, the wormholes in general dimensions are summarized in appendix~\ref{app:generald}, and the on-shell actions of the wormholes are computed in appendix~\ref{app:actions}.

\section{Complex critical points and holography}
\label{sec:complexcp}

Let us consider three-dimensional Einstein gravity coupled to a single scalar field $\phi$ with a potential $V(\phi)$. The Euclidean action is
\begin{align}
    I_E=-\frac{1}{16\pi G_N}\int d^3x\,\sqrt{g}\left[R
    -\frac12(\partial\phi)^2-V(\phi)\right]
    +I_{\partial},
\label{eq:action}
\end{align}
where $R$ is the Ricci scalar of $g_{\mu\nu}$, $(\partial\phi)^2\equiv g^{\mu\nu}\partial_\mu\phi\,\partial_\nu\phi$, and $I_{\partial}$ stands for the Gibbons--Hawking term and the holographic counterterms. The equations of motion (EOM) are 
\begin{align}
R_{\mu\nu}-\frac{1}{2}
R\,g_{\mu\nu}&=\frac{1}{2}\left[\partial_\mu\phi\,\partial_\nu\phi
-g_{\mu\nu}\left(\frac12(\partial\phi)^2+V(\phi)\right)\right],
&
g^{\mu\nu}\nabla_\mu\nabla_\nu\phi&=V'(\phi).
\label{eq:eom}
\end{align}
where $\nabla_\mu$ is the covariant derivative of $g_{\mu\nu}$. 

We take $V$ to be real for real $\phi$ and analytic, so that it extends to complex values of $\phi$ and obeys $V(\phi^*)=V(\phi)^*$, where the star denotes complex conjugation. A critical point $\phi_c$ of the potential, $V'(\phi_c)=0$, gives a solution of \eqref{eq:eom} with constant scalar and $R_{\mu\nu}=V(\phi_c)\,g_{\mu\nu}$, where $V(\phi_c)/2$ acts as an effective cosmological constant. Fluctuations of $\phi$ around it have mass squared $m^2=V''(\phi_c)$.

\subsection{Real and complex critical points}\label{sec:realcomplex}
A generic potential admits both real and complex critical points. Although real ones are more often discussed, complex critical points are more typical, and they appear in conjugate pairs since $V'(\phi_c^*) = V'(\phi_c)^* = 0$. 

In the following, we recall the standard holographic dictionary at a real critical point with negative potential \cite{GKP98,Witten98}, extend it to complex critical points, and single out the pairs we would like to focus on in this paper. Real critical points with positive potential, to which our extension does not apply directly, will be discussed in the end.

\paragraph{Real critical points with negative potential}~\par 
If $\phi_c$ is real and $V(\phi_c)<0$, the solution is AdS$_3$ with radius $L$ given by 
\begin{align}
    L^2=-2/V(\phi_c).
\end{align}
In a flat slicing, the maximally symmetric solution is given by 
\begin{align}
    ds^2=L^2\,dA^2+e^{2A}\,(dx_1^2 + dx_2^2). 
    \label{eq:vacuum}
\end{align}
The theory expanded around $\phi_c$ is dual to a CFT$_2$ via AdS/CFT \cite{Maldacena97}, and their relation is given by the GKP--W dictionary \cite{GKP98,Witten98}, 
\begin{align}
    Z_{\rm CFT}[J]=Z_{\rm grav}[J]\simeq e^{-I_E^{\text{on-shell}}[J]},
    \label{eq:GKPW}
\end{align}
where $Z_{\rm CFT}[J]=\langle\exp(-\int d^2x\,J\,\mathcal O)\rangle_{\rm CFT}$ is the CFT partition function with source $J$, and $Z_{\rm grav}[J]$ is the gravitational path integral (GPI) with the boundary condition $\phi-\phi_c\simeq J(x)\,e^{-(2-\Delta)A}$ at
$A\to+\infty$. For small $G_N$, it is dominated by a solution. We denote its action as  $I_E^{\text{on-shell}}[J]$. 
Quantities in CFT$_2$ and AdS$_3$ are related by
\begin{align}
c=\frac{3L}{2G_N},\qquad
\Delta(\Delta-2)=m^2L^2=-\frac{2\,V''(\phi_c)}{V(\phi_c)},
\label{eq:GKPW2}
\end{align}
where $c$ is the central charge \cite{BH86} of the CFT$_2$, and $\Delta$ is the scaling dimension of the scalar operator $\CO$ dual to $\phi$.

\paragraph{Complex critical points}~\par
A generic potential also has critical points at complex values of $\phi$. In fact, they appear more frequently than real ones. They come in complex-conjugate pairs $\phi_\pm$, with $\phi_- = \phi_+^*$, $V(\phi_-)=V(\phi_+)^*$ and $V''(\phi_-)=V''(\phi_+)^*$. At such a complex critical point, \eqref{eq:vacuum} still solves the EOM, while $L^2$ becomes complex.

While the complexified AdS radius $L$ only enters the EOM as $L^2$, there are two branches of the square root and we need to specify it since the action \eqref{eq:action} contains $\sqrt{g}$. Unless $V(\phi_c)$ is real and positive, we take the branch with positive real part, 
\begin{align}
    L = \sqrt{-2/V(\phi_c)},\qquad {\rm Re}\,L>0.
    \label{eq:rule}
\end{align}
In other words, the square root here stands for the principal value. Under this convention, $L_- = L_+^*$ for $L_{\pm} \equiv \sqrt{-2/V(\phi_\pm)}$.
We will treat the square root appearing in the measure $\sqrt{g}$ and the scaling dimension $\Delta = 1+ \sqrt{1+m^2L^2}$ in the same way. 

As a consequence of this choice of branch, a complex conjugate pair of critical points $\phi_c=\phi_\pm$ corresponds to a pair of CFT$_2$ with complex conjugate CFT data: central charges, scaling dimensions and OPE coefficients.

Note that \eqref{eq:rule} is just a choice, and we do not claim the other branch is invalid. This branch choice is, however, convenient in the following sense. 
In fact, even in the conventional AdS vacuum case, the square root also has two branches, where we usually choose the positive root and discard the negative one. The choice \eqref{eq:rule} automatically includes this case and makes the continuation from negative $V(\phi_c)$ to complex $V(\phi_c)$ smooth. Moreover, as we will see later, a complex domain wall solution connecting an AdS critical point and a complex critical point also automatically chooses \eqref{eq:rule} if it satisfies the Kontsevich--Segal--Witten (KSW) \cite{KS21complex,Witten21complex} criterion.

\paragraph{The case of interest: complex conjugate pairs with nearly positive potential}~\par 
In this paper, we focus on complex conjugate pairs at which the potential lies just above and just below the cut,
\begin{align}
V(\phi_\pm)=\frac{2}{\ell^2}\,(1\pm i\,\delta),\qquad \ell>0,\qquad 0<\delta\ll1 ,
\label{eq:focus}
\end{align}
where $\phi_+$ ($\phi_-$) denotes the point at which $\operatorname{Im}V>0$ ($\operatorname{Im}V<0$). We consider
these pairs because the geometry at such a critical point is close to de Sitter space.
At these points the rule \eqref{eq:rule} gives
\begin{align}
L_\pm=\pm i\,\ell\left(1\mp\frac{i\,\delta}{2}\right)+O(\delta^2),\qquad
L_-=L_+^*,
\label{eq:Lpm}
\end{align}
and \eqref{eq:GKPW2} then gives
\begin{align}
c_\pm=\frac{3L_\pm}{2G_N}\simeq\frac{3\ell}{2G_N}\left(\pm i+\frac{\delta}{2}\right),
\qquad
\Delta_\pm=1+\sqrt{1-\frac{2V''(\phi_\pm)}{V(\phi_\pm)}}\,.
\label{eq:cDelta}
\end{align}
The metric \eqref{eq:vacuum} at $\phi_\pm$ is
\begin{align}
ds^2=L_\pm^2\,dA^2+e^{2A}\,\left(dx_1^2+dx_2^2\right)
\simeq-\ell^2\,(1\mp i\,\delta)\,dA^2+e^{2A}\,\left(dx_1^2+dx_2^2\right) ,
\label{eq:dSlike}
\end{align}
which is nothing but Lorentzian dS$_3$ of radius $\ell$ in flat slicing, with $A$ playing the role of time, up to the factor $1\mp i\delta$. In this sense, the critical points \eqref{eq:focus} are de Sitter-like. We are interested in holography for the corresponding pair of complex-conjugate CFTs, for example in geometries with two asymptotic boundaries, with a CFT on one side and its complex conjugate on the other.

\begin{figure}[ht]
    \centering
    \includegraphics[width=.96\linewidth]{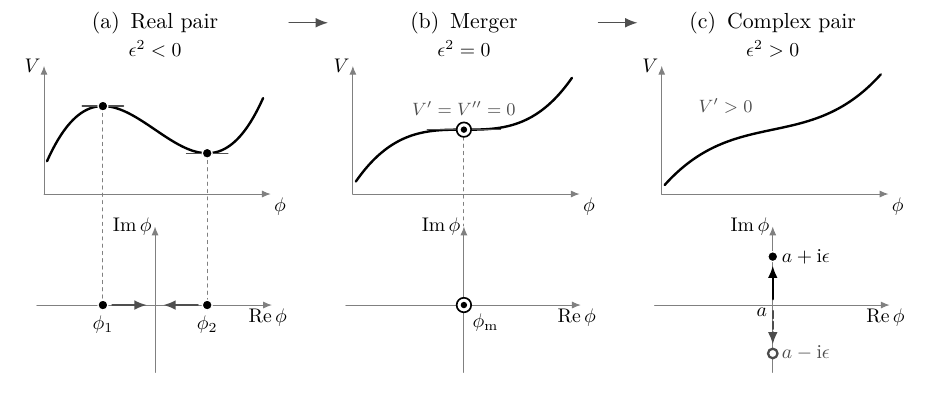}
    \caption{The collision in \eqref{eq:merger} for $V'''_m>0$. The upper row shows the real potential and the lower row shows the critical points in the complex $\phi$-plane. }
    \label{fig:collision}
\end{figure}

Such a pair arises when two real critical points with $V>0$ collide. If they merge at $\phi=\phi_m$, where $V'=V''=0$ and $V'''\neq0$, then close to the merger 
\begin{align}
V'(\phi)\simeq\frac12\,V'''_m\left[(\phi-a)^2+\epsilon^2\right],
\label{eq:merger}
\end{align}
with $V'''_m\equiv V'''(\phi_m)$, $a\simeq\phi_m$ and a small real $\epsilon^2$. For $\epsilon^2<0$ there are two real critical points at $\phi=a\pm|\epsilon|$, and for $\epsilon^2>0$ they turn into $\phi_\pm=a\pm i\epsilon$, which is of the type \eqref{eq:focus} with
\begin{align}
    \ell^2\simeq\frac{2}{V(\phi_m)}\,,\qquad
    \delta\simeq\frac{\kappa\,\epsilon^3}{3}\,,\qquad
    \frac{V''(\phi_\pm)}{V(\phi_\pm)}\simeq\pm i\,\kappa\,\epsilon,\qquad
    \kappa\equiv\frac{V'''_m}{V(\phi_m)}\,.
    \label{eq:Vpm}
\end{align}
Here, the sign of $\epsilon$ is chosen such that $\delta>0$. A pair created in a collision thus stays close to the real axis, and the imaginary part of the potential there is suppressed by $\epsilon^3$. See figure \ref{fig:collision} for a sketch. 

Again, the holographic duals of this pair are a pair of complex conjugate CFT$_2$, and close to the
collision \eqref{eq:Vpm} gives $\Delta_\pm=2\mp i\,\kappa\,\epsilon+O(\epsilon^2)$. This has a similar form to that found in the merger of two RG fixed points in quantum field theories~\cite{KLSS09,GRZ18}. 
The collision considered here is nevertheless not the gravitational counterpart of that merger. The counterpart is the collision of two real critical points with $V<0$, which are dual to ordinary CFTs~\cite{FHMS19}. Here the points that collide have $V>0$ and are not dual to unitary CFTs, and the central charges of the pair lie close to the imaginary axis instead of the real axis. 

\paragraph{Real critical points with positive potential}~\par 

Before proceeding, let us briefly comment on real critical points with $V(\phi_c)>0$, although we will not treat them directly in this paper. Such critical points are conventionally considered as dS vacua in literature. At such a critical point, \eqref{eq:vacuum} describes Lorentzian dS$_3$ of radius $\ell$ in flat slicing, with $\ell^2=-L^2 = 2/V(\phi_c)$ and $A$ playing the role of time. Now $V(\phi_c)$ lies on the cut. The two branches of the square root are $L = \pm i \ell$, so our rule \eqref{eq:rule} does not choose between them.

If we persist with $L=\pm i\ell$, \eqref{eq:GKPW} gives $c=\pm{3i\,\ell}/{2G_N}$ and $\Delta(\Delta-2)=-m^2\ell^2$. This is the form that the dictionary takes in proposals for a CFT$_2$ dual of dS$_3$ that are based on a continuation from AdS. See, for example \cite{Maldacena02,HNTT21}. 
In the usual study of dS/CFT, a specific branch is often taken for $c$ as a convention, while if taking only one branch or both for $\Delta$ varies in different proposals \cite{Strominger01,Maldacena02,ILN20}. 

By contrast, our point of view is that the two branches in this case correspond to two complex CFTs, and should be considered separately. The motivation why we would like to consider complex conjugate critical points with nearly positive potential is because we want to split them. In fact, the other way around, a real critical point with $V>0$ itself is not capable in our treatment and should be considered as limits of complex critical points. 

Another way of saying this is that, to treat a critical point with positive potential under \eqref{eq:rule}, an $i\epsilon$ prescription is needed. However, depending on how the $i\epsilon$ is chosen, there are two complex conjugate CFTs,\footnote{This is similar to the familiar statement that a real Lorentzian metric lies on the boundary of the domain of KSW allowable complex metrics and is reached from its interior in two ways, which correspond to the two possible rotations of the time contour \cite{Witten21complex}. } and we would like to separate them and consider both. 




\subsection{Holographic RG flows and the validity of the dictionary}
\label{sec:hypothesis}

Throughout this paper, we assume that the GKP--W dictionary \eqref{eq:GKPW}, with branch choice \eqref{eq:rule}, remains valid at the complex critical points \eqref{eq:focus}. In other words, there exists a pair of complex CFTs~\cite{GRZ18,GRZ18-2}, which are complex conjugates of each other, with central charges $c_\pm$ and a scalar operator of dimension $\Delta_\pm$ given by \eqref{eq:cDelta}, whose correlation functions are computed by the gravitational theory expanded around $\phi_\pm$ in the usual way. Since this is not guaranteed by the standard AdS/CFT correspondence, we treat it as a working hypothesis.

\begin{figure}
\centering
\includegraphics[width=15cm]{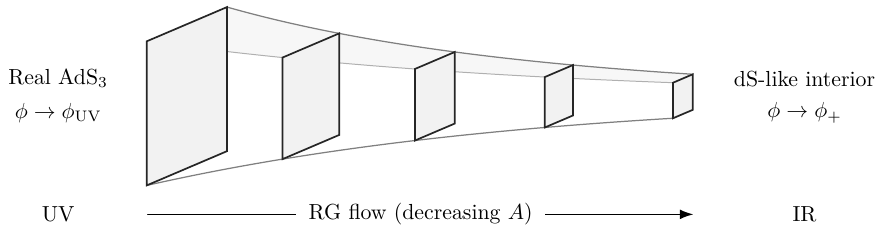}
\caption{A domain wall of the form \eqref{eq:metricA} connecting real AdS$_3$ to a dS-like interior. The squares show the $A={\rm const.}$ slices parameterized by $(x_1,x_2)$ along the flow.}
\label{fig:RGsketch}
\end{figure}

This hypothesis is supported by the following fact, which we demonstrate in appendix~\ref{app:flows} with an explicit example: 
\begin{quote}
\emph{A critical point of the type \eqref{eq:focus} can be the infrared fixed point of a holographic RG flow departing from an ordinary real AdS$_3$ vacuum of the same potential.}
\end{quote}
Let us consider the usual flat-sliced domain-wall ansatz \cite{FGPW99} for \eqref{eq:eom},
\begin{align} 
    ds^2=dr^2+e^{2A(r)}\left(dx_1^2 + dx_2^2\right),\qquad \phi=\phi(r),
    \label{eq:dw}
\end{align}
where $A$ is the logarithm of the RG scale of the dual theory. We allow $\phi$ to be complex along the flow. We would like to keep the RG scale real, so we take $A$ and $(x_1,x_2)$ to be real and use $A$ as the coordinate along the flow:
\begin{align}
    ds^2=L(A)^2\,dA^2+e^{2A}\left(dx_1^2 + dx_2^2\right),\qquad
    L(A)\equiv\frac{dr}{dA}\,.
\label{eq:metricA}
\end{align}
Note that the proper radial distance $r$ is then complex. In the ultraviolet (UV), i.e.\ $A\to+\infty$, the scalar field approaches a real critical point $\phi_{\rm UV}$ with $V<0$ as $\phi-\phi_{\rm UV}\simeq\lambda\,e^{-(2-\Delta_{\rm UV})A}$, and $L(A)$ approaches the AdS radius $L_{\rm UV}>0$. Therefore, the solution is asymptotically real AdS$_3$, and the flow is triggered by deforming the UV CFT by a relevant operator of dimension $\Delta_{\rm UV}$ with coupling $\lambda$. In the IR, i.e.\ $A\to-\infty$, the scalar field approaches $\phi_+$ as $\phi-\phi_+\propto e^{(\Delta_+-2)A}$, which is the way an RG flow arrives at a fixed point along an irrelevant operator, and $L(A)^2$ approaches $-2/V(\phi_+)$, such that the interior of the solution is the complex dS-like region \eqref{eq:dSlike}. 
Since the flow stays on the real axis for real $\lambda$, the coupling $\lambda$ has to be complex. 
The complex conjugate of a flow is again a flow, which has the coupling $\lambda^*$ and ends on $\phi_-$. See figure \ref{fig:RGsketch} for a sketch, and appendix~\ref{app:flows} for an explicit example. 

Let us then look at the branch of $\sqrt g$ along such a flow. An interesting observation is that, if we require the branch choice \eqref{eq:rule} to be applicable at every $A$, but not only at the $A\rightarrow\pm\infty$ where the flow reaches critical points, it is necessary to have
\begin{align}
    L(A)^2\notin(-\infty,0\,]\qquad\text{for all }A.
    \label{eq:allowable}
\end{align}
This is nothing but the KSW criterion \cite{KS21complex,Witten21complex} for the metric to be allowable. In this paper, we do not require this to hold along the entire flow, but it is intriguing to note this coincidence. 

The argument for the hypothesis then goes as follows. Since the asymptotic region of these solutions is ordinary real AdS$_3$, the standard GKP--W prescription, including holographic renormalization, applies at their boundary and expresses observables of the deformed UV CFT. The long-distance behavior of these observables is controlled by the interior of the solution, i.e.\ the neighborhood of $\phi_+$. Moreover, on the flows satisfying \eqref{eq:allowable}, the rule \eqref{eq:rule} applies without interruption from the boundary to the interior. Therefore, if we trust the dictionary along the whole flow, the dictionary at $\phi_+$ is inherited from that at the real UV fixed point. Thanks to the symmetry under complex conjugation, the coupling $\lambda^*$ leads to $\phi_-$ in the same way.\footnote{The same construction applies to a real critical point with $V>0$. On the other side of the collision in our example, a flow with a complex coupling ends on such a point with $L(A)\to+i\ell$, and its complex conjugate ends on the same point with $L(A)\to-i\ell$, as shown in appendix~\ref{app:realdS}. 
Therefore, the two CFTs of a real critical point with $V>0$ and $\Delta>2$, i.e.\ $V''<0$, are the IR ends of two complex-conjugate deformations of a single real CFT.}

We would like to emphasize that this is a plausibility argument rather than a derivation. In the rest of this paper, we will simply assume the hypothesis and work directly at the complex critical points, including those who are not necessarily IR fixed points of a unitary UV CFT, using \eqref{eq:GKPW} with the complex data \eqref{eq:Lpm} and \eqref{eq:cDelta}.

\section{Complex conjugate interface CFTs and slow-roll inflation}\label{sec:interface_holo}

In section~\ref{sec:complexcp}, we have studied the holography associated with complex critical points and their interplay with ordinary AdS critical points. Such a complex critical point corresponsd to a nonunitary CFT with complex data, and hence does not describe an ordinary quantum system by its own right. 

In this section, we study the holography associated with the complex conjugate CFT pairs corresponding to the complex conjugate critical points of the type \eqref{eq:focus}. We denote the CFT corresponding to $\phi_{\pm}$ as CFT$_{\pm}$. 
The keypoint is that, by paring CFT$_+$ and CFT$_-$ properly in a time-reflection symmetric way, they prepare an ordinary quantum state in the Hilbert space of an ordinary quantum system. 

In the following, we introduce the most simple example: a plane on which CFT$_+$ occupies one half, and CFT$_-$ occupies the other half, and explain the general mechanism. We then construct its gravity dual for a general potential when the pair is close to its collision in section~\ref{sec:twoends}. The solution is complex, and it is invariant under a reflection accompanied by complex conjugation. This allows us to continue it to Lorentzian signature, which we study in section~\ref{sec:inflation}. It describes an expanding universe which undergoes slow-roll inflation, with a number of $e$-folds controlled by $\epsilon$, the distance between $\phi_+$ and $\phi_-$. In section \ref{sec:numerical_cosmo}, we present numerical solutions in some explicit potential, and see how the universe in the Lorentzian signature evolves after the slow-roll inflation.

\subsection{Complex-conjugate CFTs and reflection}
\label{sec:reflection}
Let us consider a plane with coordinates $(x_1,x_2)$, and place 
\begin{align}\label{eq:complexinterface}
    \text{CFT$_+$ on $x_2>0$ and CFT$_-$ on $x_2<0$},
\end{align}
joined along the line $x_2=0$. Since CFT$_-$ is the complex conjugate of CFT$_+$, this configuration is invariant under the reflection $x_2\to-x_2$ combined with complex conjugation. This is nothing but the symmetry of a path integral which computes the norm of a state. Regarding $x_2$ as the Euclidean time, the path integral over $x_2<0$ prepares a state $|\Psi\rangle$ on the line $x_2=0$, and that over $x_2>0$ prepares $\langle\Psi|$. The whole partition function computes $\langle\Psi|\Psi\rangle$. 

Hold on, this might be too quick. It is not automatic for a general complex CFT pair to admit such a state interpretation.\footnote{One obvious counterexample is as follows. Consider a real nonunitary CFT on the plane, then the $x_2>0$ half and the $x_2 < 0$ half are complex conjugate to each other. However, the partition function does not compute the inner product of an ordinary quantum state because of the lack of reflection positivity.} 
Let us make the argument more precise. Consider a single unitary CFT which admits two complex conjugate IR fixed points, CFT$_+$ and CFT$_-$, under the RG flow when deformed by the operator $\mathcal O$ with the couplings $\lambda$ and $\lambda^*$. Our holographic setup is in such a situation as discussed section \ref{sec:hypothesis}.
Let us then take this unitary CFT, and turn on the coupling $\lambda$ on $x_2>0$ and $\lambda^*$ on $x_2<0$. The path integral over $x_2<0$ defines a state $|\Psi_\lambda\rangle$ in the Hilbert space of the original unitary CFT on the line $x_2=0$, and the path integral over $x_2>0$, which has the complex-conjugate coupling, defines $\langle\Psi_\lambda|$. Therefore,
\begin{align}
    Z=\langle\Psi_\lambda|\Psi_\lambda\rangle>0 .
    \label{eq:norm}
\end{align}
At distances from the line which are much larger than the scale set by $\lambda$, the two half-planes are described by CFT$_+$ and CFT$_-$. In this sense, although neither of the two CFTs is unitary, the pair arranged in this reflection-symmetric way prepares a quantum state. 

\begin{figure}[ht]
    \centering
    \includegraphics[width=.92\linewidth]{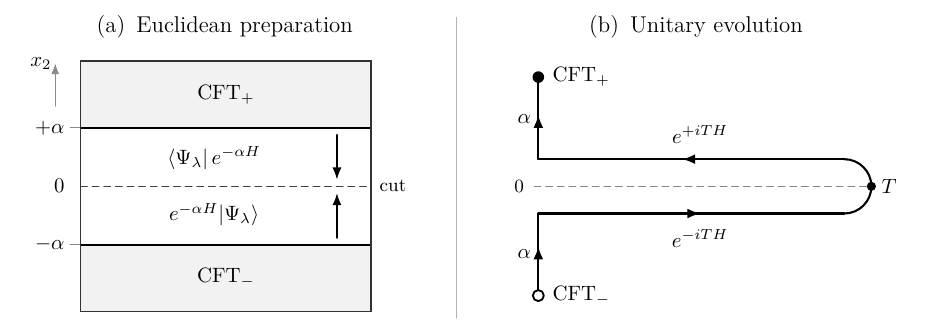}
    \caption{The setup described in \eqref{eq:complexinterface_tri}. (a) The lower half prepares $e^{-\alpha H}|\Psi_\lambda\rangle$ at the $x_2 = 0$. The upper half prepares its bra. (b) The Schwinger--Keldysh contour of $e^{-iT H}e^{-\alpha H}|\Psi_\lambda\rangle$. }
    \label{fig:preparation}
\end{figure}

We can engineer infinitely many nontrivial states under the same logic. Another simple but interesting example is to divide the plane into three parts: $x_2 < -\alpha$, $-\alpha < x_2 <\alpha$, $\alpha<x_2$, and then put 
\begin{align}\label{eq:complexinterface_tri}
    \text{CFT$_+$ on $x_2>\alpha$, CFT$_-$ on $x_2 <-\alpha$, and unitary CFT on $|x_2|<\alpha$}.
\end{align}
This path integral prepares $e^{-\alpha H}|\Psi_\lambda\rangle$ at $x_2=0$, where $H$ is the Hamiltonian of the unitary CFT. The Lorentzian continuation of this setup describes $e^{-iT H}e^{-\alpha H}|\Psi_\lambda\rangle$, which can be interpreted as a quench dynamics whose initial state is prepared by a non-Hermitian Hamiltonian with dissipation and subsequent dynamics is given by a Hermitian gapless Hamiltonian. See figure \ref{fig:preparation} for a sketch. 

The setup \eqref{eq:complexinterface} can be considered as the $\alpha\rightarrow 0$ limit of the setup \eqref{eq:complexinterface_tri}. More setups will be discussed in section \ref{sec:seed}. In the following, we focus on the most simple case \eqref{eq:complexinterface}, and study its gravity dual. 

\subsection{Janus ansatz and complex bulk solutions}
\label{sec:twoends}
In the gravity dual of \eqref{eq:complexinterface}, the scalar field approaches $\phi_+$ on the part of the boundary with $x_2>0$ and $\phi_-$ on the part with $x_2<0$. The complex conjugate of a solution with these boundary conditions, reflected in $x_2$, satisfies the same boundary conditions. We therefore look for a solution which is invariant under this operation. We will see that such a solution admits a real Lorentzian continuation.\footnote{Related but different holographic setups include interfaces between CFTs with complex conjugate marginal deformations, dual to a real AdS$_3$ metric with a complex scalar field \cite{KMNT25,HKMNT25,CG26}, two Lorentzian CFTs joined at a spacetime interface \cite{Suzuki25}, and interfaces between two dS/CFTs with different dS radii but the same choice of branch \cite{Li26}.} 

\begin{figure}[ht]
\centering
\includegraphics[width=0.9\textwidth]{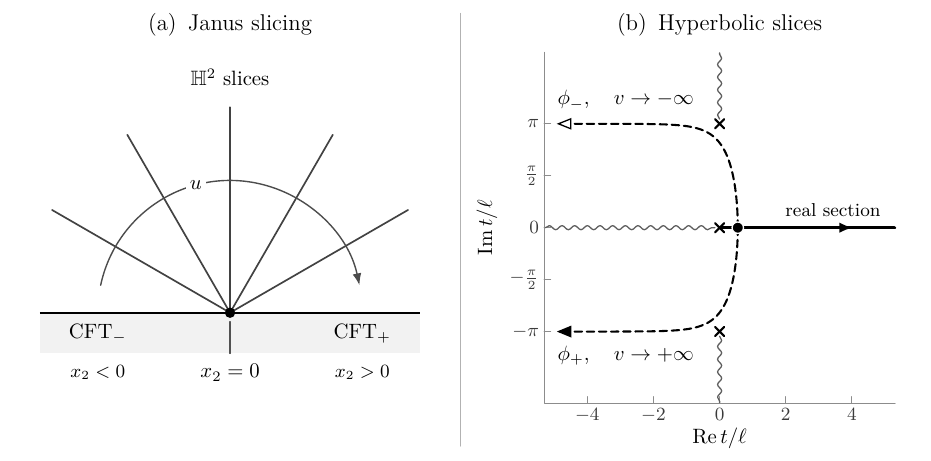}
\caption{(a) A sketch of the Janus ansatz \eqref{eq:real_janus}
(b) The complex $t$-plane of the solution with two ends. Crosses are the points at which $e^{A}=\ell\sinh(t/\ell)$ vanishes, which are branch points of the solution, and wavy lines are cuts. The thick line is the real section $t>0$, with the direction of time. The two ends, at $\phi_+$ (black) and at $\phi_-$ (white), are the regions to which the arrows point. The dashed curve is the contour \eqref{eq:curve}. It crosses the real section at $t=\frac{\ell}{2}\log3$ (dot), passes below and above $t=0$, and approaches the lines $\operatorname{Im}t=\mp\pi\ell$.}
\label{fig:state}
\end{figure}

Since the interface CFT \eqref{eq:complexinterface} preserves exactly a half of the conformal symmetry, it it convenient to use the Janus ansatz \cite{BGH03} for its bulk solution 
\begin{align}\label{eq:real_janus}
    ds^2=du^2+e^{2A(u)}\,ds^2_{\mathbb{H}^2},\qquad \phi=\phi(u), 
\end{align}
where $ds^2_{\mathbb{H}^2}$ is the Poincar\'e metric for a hyperbolic disk $\mathbb{H}^2$. 
See figure~\ref{fig:state}(a) for a sketch.
Note that while the metric in the ansatz looks as if it was Euclidean, we treat $u$ as a complex variable. Looking for the bulk dual involves identifying its contour on the complex-$u$ plane. 

For later convenience, we introduce $t\equiv iu$ and directly work on 
\begin{align}
    ds^2=-dt^2+e^{2A(t)}\,ds^2_{\mathbb{H}^2},\qquad \phi=\phi(t). 
    \label{eq:open}
\end{align}
This convention may look stranger since it looks as if it was Lorentzian, but we emphasize again that both $t$ and \eqref{eq:open} are complex. A solution is a pair of analytic functions $A(t)$ and $\phi(t)$, and a metric is obtained by restricting $t$ to a curve in the complex-$t$ plane.

\paragraph{Pure AdS$_3$ in this convention}~\par
To get used to this convention, let us see how the familiar Poincar\'e AdS$_3$ is described in it. The boundary dual is a unitary CFT defined on the plane.
The metric of Poincar\'e AdS$_3$ can be written as 
\begin{align}
    ds^2 = \frac{dz^2+dx_1^2+dx_2^2}{z^2} = du^2 + \cosh^2(u) \frac{dx_1^2 +dy^2}{y^2} = du^2 + \cosh^2(u) \,ds^2_{\mathbb{H}^2} , 
\end{align}
where $z = y/\cosh(u)$ and $x_2 = y\,\tanh(u)$. The solution runs along real $u\in(-\infty,\infty)$, approaching the $x_2\gtrless 0$ half of the asymptotic boundary at $u \rightarrow \pm \infty$, and turns out to be real. In the complex-$t$ plane, the contour runs along the imaginary axis. The reflection symmetry of configuration allows it to have a real Lorentzian continuation which is described by real $t$ with the metric
\begin{align}\label{eq:vacuum_WDW}
    ds^2 = -dt^2 + \cos^2(t)\,ds^2_{\mathbb{H}^2} ,
\end{align}
This describes the Wheeler--DeWitt (WDW) patch dual to the unitary CFT's ground state realized at $x_2 = 0$, where real $t$ can be regarded as the modular time in this WDW patch. This WDW patch \eqref{eq:vacuum_WDW} can also be regarded as a big bang-big crunch cosmology.  

\paragraph{Equations of motion and boundary conditions}~\par
Let us then proceed and consider the gravity dual of our case \eqref{eq:complexinterface}. The EOM \eqref{eq:eom} become
\begin{align}
\ddot\phi+2\dot A\,\dot\phi+V'(\phi)=0,
\qquad
\dot A^2=e^{-2A}+\frac{\dot\phi^2}{4}+\frac{V(\phi)}{2}\,,
\qquad
\ddot A=-e^{-2A}-\frac{\dot\phi^2}{2}\,,
\label{eq:openeom}
\end{align}
where dots are derivatives with respect to $t$. For real $t$, $A$ and $\phi$, these are the equations of a homogeneous universe with hyperbolic spatial slices and scale factor $e^{A}$, but we emphasize again our $t$ here is complex.

We are going to look for a solution which is described by a contour on the complex-$t$ plane, whose two ends approaches the $x_2\gtrless$ half of the asymptotic boundary, respectively. Therefore, at the two ends of the contour, $e^{2A}\to+\infty$ and $\phi \rightarrow \phi_{\pm}$, and geometry is dS-like \eqref{eq:dSlike}, now sliced by hyperbolic planes. With
real $A$, 
\begin{align}
    ds^2\simeq L_\pm^2\,dA^2+e^{2A}\,ds^2_{\mathbb{H}^2},
    \qquad
    \phi-\phi_\pm\simeq J_\pm\,e^{(\Delta_\pm-2)A}+C_\pm\,e^{-\Delta_\pm A},
    \label{eq:ends}
\end{align}
at the two ends. Recall that 
\begin{align}
    L_{\pm} = \sqrt{-2/V(\phi_\pm)}, \qquad \Delta_{\pm} = 1+ \sqrt{1-2V''(\phi_{\pm})/V(\phi_{\pm})}. 
\end{align}
The coefficient $J_\pm$ is the source of the operator $\mathcal O$ of CFT$_\pm$, which is absent in the setup \eqref{eq:complexinterface}, while $C_\pm$ gives its expectation value. Therefore, at the two ends of the contour describing the solution, we impose
\begin{align}
J_+=J_-=0, 
\label{eq:nosource}
\end{align}
and require the invariance under complex conjugation combined with the exchange of the two ends.

\paragraph{Universal analytic solutions at small $\epsilon$}~\par
Since we are considering the situation where the two critical points $\phi_\pm$ are very close to each other, i.e. $\epsilon$ is small, we are able to obtain some universal analytic solutions independent from the details of the potential $V(\phi)$.

It is possible (but not straightforward) to notice that the pair 
\begin{align}
    \phi(t) 
    &= a+2\left(\sqrt{\frac{\epsilon}{\pi\kappa}} -\frac{\gamma\,\epsilon}{\pi}\right)\left(1-e^{-2t/\ell}\right)^{-1} -\frac{\epsilon}{\pi}\log\left(e^{2t/\ell}-1\right) + O(\epsilon^{3/2}), \label{eq:twoendsphi}\\
    e^{2A(t)}& = \ell^2\left[\sinh^2\frac{t}{\ell} -\frac{\epsilon}{4\pi\kappa}\,\cosh\frac{2t}{\ell}\right] + O(\epsilon^{3/2}), \label{eq:twoends}
\end{align}
where $\kappa={V'''_m}/{V_m}$ and $\gamma=1/2+2V_mV''''_m/3(V'''_m)^2$, gives a bulk solution on the contour\footnote{Note that this contour is just a representative example. Every contour continuously deformable from it also describes the same solution.} 
\begin{align}
    t(v)=\frac{\ell}{2}\log3-\ell\left(\log\cosh\, v+i\pi\,\tanh\, v\right) + O(\epsilon^{3/2}),
    \qquad (v\in\mathbb R) 
    \label{eq:curve}
\end{align}
which is shown in figure~\ref{fig:state}(b). 
This contour approaches the lines $\operatorname{Im}t=\mp\pi\ell$ at $v\rightarrow\pm \infty$, where $\phi(t)$ and $A(t)$ satisfies the boundary condition imposed at the $x_2 \gtrless 0$ half of the asymptotic boundary. The solution has the symmetry 
\begin{align}
    \phi|_{-v} = \left(\phi|_{v}\right)^*, \qquad A|_{-v} = \left(A|_{v}\right)^*,
\end{align}
which is a generalization of the usual Euclidean time reflection symmetry. This feature allows the solution to admit a real Lorentzian continuation. 
As a function of $t$, this is nothing but 
\begin{align}\label{eq:symt}
    \phi(t^*) = \phi(t)^*, \qquad A(t^*) = A(t)^*,
\end{align}
which implies they are real for real $t$. Therefore, with this coordinate, real $t$ automatically serves as a Lorentzian time coordinate of the continuation, which is the major reason why it is convenient.  

Note that \eqref{eq:twoendsphi} and \eqref{eq:twoends} are expansions in $\epsilon$ at a fixed $t$, and the terms we neglected are not small for every $t$. They are small along the contour \eqref{eq:curve}. On the real axis of $t$, on the other hand, they are small only for $\sqrt{\epsilon/\kappa}\ll t/\ell\ll1/\sqrt{\kappa\epsilon}$. Near $t=0$, the second term in \eqref{eq:twoends} becomes comparable to the first one, and at late times, the terms of higher orders in $\epsilon$ grow as powers of $\sqrt{\kappa\epsilon}\,t/\ell$. The evolution at later times will be discussed in section~\ref{sec:inflation}.

\subsection{Lorentzian continuation and slow roll inflation}
\label{sec:inflation}

Let us then consider the cosmology described by the Lorentzian continuation of the solution \eqref{eq:twoends}, which will turn out to be a slow-roll inflating cosmology followed by a big bang.
This corresponds to the quantum state $|\Psi\rangle$ prepared by the CFT path integral \eqref{eq:complexinterface}. 
The correspondence is analogous to the statement that the CFT ground state in the usual AdS/CFT corresponds to a WDW patch which itself describes a big bang-big crunch cosmology with negative spacetime curvature. 

To this end, we can directly read \eqref{eq:twoends} as a Lorentzian configuration on real $t$ axis. At the limit $\epsilon \rightarrow 0$, the metric reduces to that of a dS$_3$ of radius $\ell$ in the slicing by hyperbolic planes~\cite{SSV01}, which covers the interior of the future light cone of a big bang singularity at $t=0$. For small but finite $\epsilon$, this describes a quasi dS universe with hyperbolic spatial slices, each of which is anchored on the line $x_2=0$ of the boundary. The big bang singularity is shifted to $t=\ell\sqrt{\epsilon}/(2\sqrt{\pi\kappa})$.

For $t/\ell\gg 1$,  the universe
expands as dS with $A\simeq t/\ell$. In this regime, the term $e^{-2A}$ in
\eqref{eq:openeom} is negligible, and the scalar field \eqref{eq:twoendsphi} becomes
\begin{align}
\phi\simeq a+2\sqrt{\frac{\epsilon}{\pi\kappa}}
-\frac{2\,\epsilon}{\pi}\left(\frac{t}{\ell}+\gamma\right){,\qquad \left(1\ll\frac{t}{\ell}\ll\frac{1}{\sqrt{\kappa\epsilon}}\right)}.
\label{eq:entry}
\end{align}
The scalar field has almost come to rest above the collision point, at a distance of $O(\sqrt{\epsilon})$, and starts to roll down slowly at $O(\epsilon)$. From here, $\phi$ is in the slow roll regime. The second equation in \eqref{eq:openeom} reduces to
\begin{align}
    \dot A^2\simeq V(\phi)/2. 
\end{align}
Note that $\dot{A}$ is often called the Hubble rate. 
In the first equation, $\ddot\phi$ is negligible, and we get 
\begin{align}
    \dot\phi\simeq-V'(\phi)/2\dot A
\end{align}
Together, they give
\begin{align} 
    \frac{d\phi}{dA}=\frac{\dot\phi}{\dot A}\simeq-\frac{V'(\phi)}{V(\phi)}
    \simeq-\frac{\kappa}{2}\left[(\phi-a)^2+\epsilon^2\right],
    \label{eq:slowroll}
\end{align}
where we used \eqref{eq:merger} and \eqref{eq:Vpm}. At the beginning, where $\phi-a\simeq2\sqrt{\epsilon/\pi\kappa}$, this gives $d\phi/dA\simeq-2\epsilon/\pi$. Since $A\simeq t/\ell$, it agrees with the term linear in $t$ in \eqref{eq:entry}, so that \eqref{eq:slowroll} continues \eqref{eq:entry} to later times. 

{Let us write down this continuation explicitly. With $A\simeq t/\ell$, the solution of \eqref{eq:slowroll} is $\phi\simeq a+\epsilon\cot\left(\kappa\epsilon\,t/2\ell+c\right)$ with a constant $c$. Matching it to \eqref{eq:entry} fixes $c$, and we get}
\begin{align}
    {\phi\simeq a+\epsilon\,\cot\left[\frac{\kappa\,\epsilon}{2}\left(\frac{t}{\ell}+\gamma\right)+\frac{\sqrt{\pi\kappa\,\epsilon}}{2}\right].}
    \label{eq:slowrollsol}
\end{align}
{When the argument of the cotangent is small, this becomes}
\begin{align}
    {{}\phi\simeq a+\frac{2\sqrt{\epsilon/\pi\kappa}}{1+\sqrt{\kappa\epsilon/\pi}\,\left(t/\ell+\gamma\right)},}
\end{align}
which reduces to \eqref{eq:entry} for $t/\ell\ll1/\sqrt{\kappa\epsilon}$. At later times, the scalar field rolls more slowly than in \eqref{eq:entry}, since $V'(\phi)$ decreases as $\phi$ approaches $a$. At later times, the scalar field rolls more slowly than in \eqref{eq:entry}, since $V'(\phi)$ decreases as $\phi$ approaches $a$.

Since $V'$ almost vanishes between the two complex critical points, the field crosses the region $|\phi-a|\lesssim\epsilon$ very slowly, and the universe inflates in the meantime.  Integrating \eqref{eq:slowroll} across this region, we obtain the number of $e$-folds
\begin{align}
    N_\text{slow} = \int dA
    \simeq\frac{2}{\kappa}\int\frac{d\phi}{(\phi-a)^2+\epsilon^2}
    \simeq\frac{2\pi}{\kappa\,\epsilon}
    \simeq\frac{2\pi}{|\operatorname{Im}\Delta_\pm|}\,.
    \label{eq:efolds}
\end{align}
The last expression follows from $\Delta_\pm\simeq2\mp i\kappa\epsilon$. Therefore, the number of $e$-folds is controlled by $\epsilon$, and it is fixed by the imaginary part of the dimension of $\mathcal O$ in the pair of CFTs. 

More precisely, \eqref{eq:efolds} is the leading term at small $\epsilon$. Let us briefly comment on the subleading correction. 
In \eqref{eq:efolds}, the integral is taken over the whole real axis of $\phi$, while the scalar field comes down to $\phi-a\simeq2\sqrt{\epsilon/\pi\kappa}$ within a time of $O(\ell)$ after the big bang, and the slow roll starts from there. The part of the integral above this value, $\frac{2}{\kappa}\int d\phi/(\phi-a)^2\simeq\sqrt{\pi/\kappa\epsilon}$, is therefore absent, and the slow roll is shorter than \eqref{eq:efolds} by $\sqrt{\pi/\kappa\epsilon}$ $e$-folds.

The duration of the slow-roll regime measured in the proper time is 
\begin{align}
    \Delta t_\text{slow} = \ell N_\text{slow} \simeq\frac{2\pi\ell}{\kappa\,\epsilon}.
\end{align}
During this slow-roll passage, the Hubble rate $\dot{A}$ gradually decreases as 
\begin{align}
    \frac{\ddot A}{\dot A^2}\simeq-\frac{1}{2}\left(\frac{d\phi}{dA}\right)^2. 
\end{align}
After the passage, the slow-roll regime breaks down, and what follows depends on the potential away from the complex conjugate CFT pair.

In our setup, the scalar field $\phi$ plays the role of an inflaton, and the slow roll inflation happens near an inflection point $V''(\phi)=0$. This kind of inflation is known as inflection point inflation~\cite{HRR84,BDKMS07,KP07,BDKM07}, and it does not require the inflaton potential to have a long and nearly flat range in order to give a large number of $e$-folds. The inflection point inflation scenario, however, suffers from a severe fine-tuning problem of the initial conditions, in the sense that the inflaton must enter the vicinity of the inflection point with an almost vanishing velocity in order for inflation to happen. In our case, this entry is automatic, since it is determined by the boundary conditions specified by the complex conjugate pair of CFTs~\eqref{eq:complexinterface}. However, this does not solve the initial value problem, but rather rephrases it as the question of why one should consider such a complex conjugate pair of CFTs.

\subsection{Numerical solutions and post slow roll behavior}\label{sec:numerical_cosmo}

So far, we have relied on the expansion at small $\epsilon$, which only depends on the potential in the vicinity of the complex conjugate pair. In this subsection, we solve the EOM \eqref{eq:openeom} numerically for two explicit potentials. We compare the results with the analytic solutions obtained above, and see how the universe evolves after the slow-roll inflation.

\begin{figure}[ht]
\centering
\includegraphics[width=0.693\textwidth]{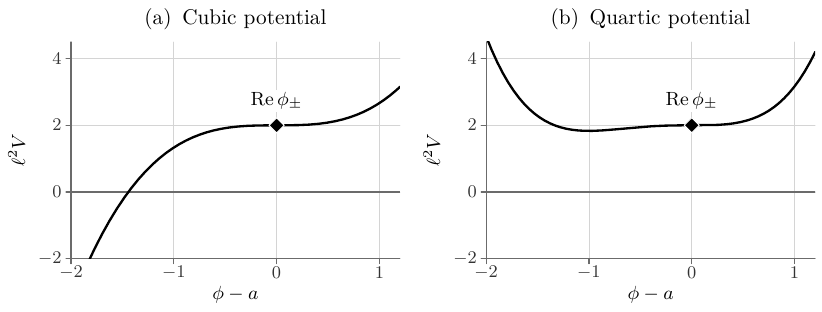}
\caption{{(a) The cubic potential \eqref{eq:Vcubic} and (b) the quartic potential \eqref{eq:Vquartic}} on the real axis, for $\epsilon=0.01$. The dot marks $\operatorname{Re}\phi_\pm$, around which both potentials are almost flat.}
\label{fig:twopotentials}
\end{figure}
\paragraph{Two examples}~\par
Let us consider the cubic potential
\begin{align}
    V(\phi)=\frac{2}{\ell^2}\left[1+\frac{(\phi-a)^3}{3}+\epsilon^2\,(\phi-a)\right],
    \label{eq:Vcubic}
\end{align}
and the quartic potential
\begin{align}
    V(\phi)=\frac{2}{\ell^2}\left[1+\frac{(\phi-a)^3}{3}+\frac{(\phi-a)^4}{4}+\frac{\epsilon^2}{2}\,(\phi-a+1)^2\right].
    \label{eq:Vquartic}
\end{align}
Since $V'(\phi)$ is proportional to $(\phi-a)^2+\epsilon^2$ for \eqref{eq:Vcubic} and to $(\phi-a+1)\left[(\phi-a)^2+\epsilon^2\right]$ for \eqref{eq:Vquartic}, both of them have the complex conjugate pair $\phi_\pm=a\pm i\epsilon$, with $\kappa=2$. They differ in $\gamma$, which is $1/2$ for \eqref{eq:Vcubic} and $3/2$ for \eqref{eq:Vquartic}, and in their behavior away from the pair. 
Recall that $\kappa={V'''_m}/{V_m}$ and $\gamma=1/2+2V_mV''''_m/3(V'''_m)^2$. 
The cubic potential has no other critical point and is unbounded from below at $\phi\rightarrow-\infty$. The quartic potential is positive on the whole real axis, with a minimum at $\phi=a-1$, where $V=11/(6\ell^2)$. See figure~\ref{fig:twopotentials} for a plot of the two potentials.

\begin{figure}[ht]
\centering
\includegraphics[width=0.65\textwidth]{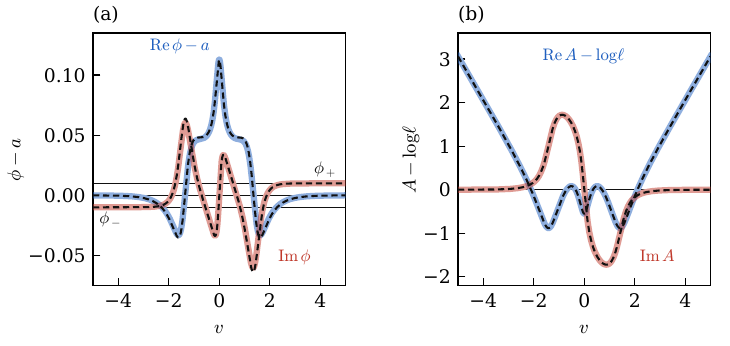}
\caption{{Numerical solution for $\epsilon=0.01$ along the contour \eqref{eq:curve}, for the cubic potential \eqref{eq:Vcubic}. (a) shows the numerical results of  $\operatorname{Re}\phi-a$ in blue and that of $\operatorname{Im}\phi$ in red. The thin horizontal lines labeled $\phi_\pm$ are $\operatorname{Im}\phi=\pm\epsilon$, i.e. the values at $\phi_\pm$. (b) shows the numerical results of $\operatorname{Re}A-\log\ell$ in blue and that of $\operatorname{Im}A$ in red. The dashed curves are the analytic solutions, \eqref{eq:twoendsphi} in (a) and \eqref{eq:twoends} in (b).}}
\label{fig:numcubic}
\end{figure}

\begin{figure}[ht]
\centering
\includegraphics[width=0.65\textwidth]{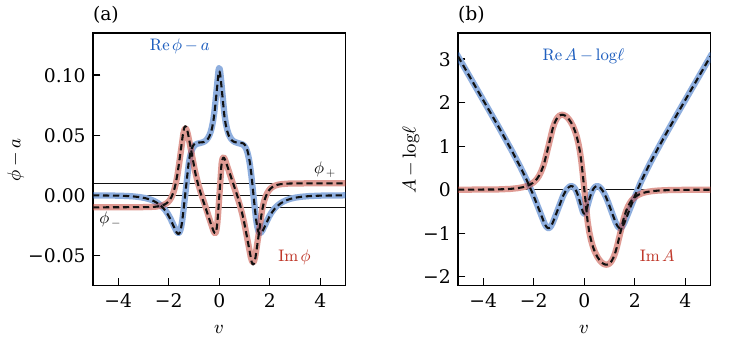}
\caption{{The same as figure~\ref{fig:numcubic}, for the quartic potential \eqref{eq:Vquartic}. The curves in (b) are indistinguishable from those in figure~\ref{fig:numcubic}(b) at this scale.}}
\label{fig:numquartic}
\end{figure}

\paragraph{Complex solutions}~\par
Thanks to \eqref{eq:symt}, a solution is specified by real data on the real axis of $t$. We take the point at which $\dot A=2/\ell$, and specify the two real numbers $\phi$ and $\dot\phi$ there. The value of $A$ then follows from the second equation in \eqref{eq:openeom}. We integrate \eqref{eq:openeom} from this point along a contour toward the end at $\phi_+$, and adjust {$\phi$ and $\dot\phi$} such that $J_+=0$ in \eqref{eq:ends}{, which is one complex condition}. The condition $J_-=0$ at the other end then follows from \eqref{eq:symt}.\footnote{The EOM \eqref{eq:openeom} do not fix the origin of $t$. We choose it such that $e^{2A}$ agrees with \eqref{eq:twoends} at $t=\frac{\ell}{2}\log3$, where the contour \eqref{eq:curve} crosses the real axis.}

The solutions for $\epsilon=0.01$ are shown in {figures~\ref{fig:numcubic} and \ref{fig:numquartic}} along the contour \eqref{eq:curve}. At the two ends, the scalar field approaches $\phi_\pm$ and $e^{2A}\rightarrow+\infty$ with real $A$, while both $\phi$ and $A$ are complex in between. They agree with the analytic solutions \eqref{eq:twoendsphi} and \eqref{eq:twoends}, including the difference between the two potentials, which comes from the term with $\gamma$. We also checked that the deviations from \eqref{eq:twoendsphi} and \eqref{eq:twoends} decrease as $\epsilon^{3/2}$ when $\epsilon$ is lowered, as expected.

\begin{figure}[ht]
\centering
\includegraphics[width=0.9\textwidth]{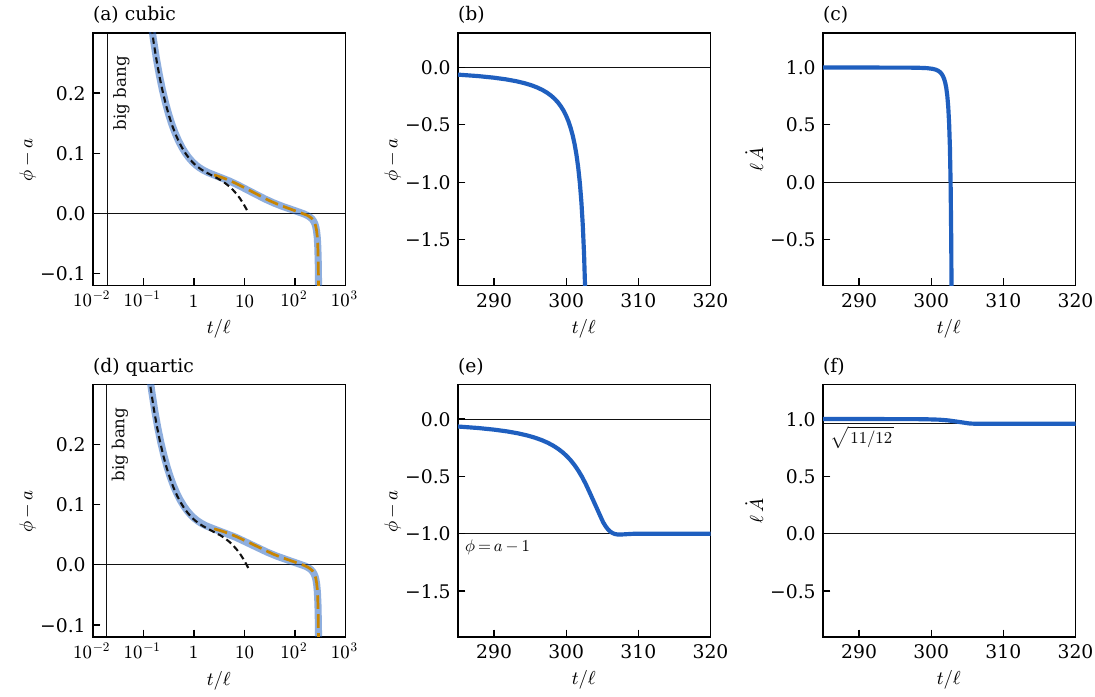}
\caption{The solutions of figures~\ref{fig:numcubic} and \ref{fig:numquartic} on the real axis of $t$, for the cubic potential \eqref{eq:Vcubic} (upper row) and the quartic potential \eqref{eq:Vquartic} (lower row). (a) and (d) show the scalar field from the big bang, which is at the {thin} vertical line. {The wide blue curve is the numerical solution, the black dashed curve is \eqref{eq:twoendsphi}, and the gold dashed curve}, drawn for $t>2.5\,\ell$, is the slow-roll solution \eqref{eq:slowrollsol}. (b) and (e) show the scalar field and (c) and (f) show the Hubble rate $\dot A$ around the end of the slow roll. The {thin lines labeled} in (e) and (f) are the minimum of the potential, $\phi=a-1$, and $\ell\dot A=\sqrt{11/12}$.}
\label{fig:numcosmo}
\end{figure}

\begin{figure}[htp]
\centering
\includegraphics[width=0.65\textwidth]{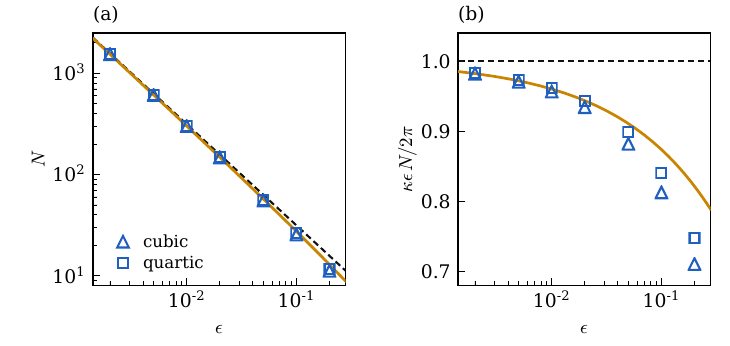}
\caption{{The time $N=t/\ell$ at which the scalar field reaches $\phi=a-1/2$ in the numerical solutions, for the cubic potential \eqref{eq:Vcubic} (triangles) and the quartic potential \eqref{eq:Vquartic} (squares). (a) shows $N$ against $\epsilon$. The black dashed line is \eqref{eq:efolds}, and the gold curve is $2\pi/\kappa\epsilon-\sqrt{\pi/\kappa\epsilon}$, which follows from \eqref{eq:slowrollsol}. (b) shows the same divided by $2\pi/\kappa\epsilon$.}}
\label{fig:numefolds}
\end{figure}

\paragraph{Real cosmologies and behaviors after the slow roll}~\par

The same solutions on the real axis of $t$ are shown in figure~\ref{fig:numcosmo}. In both examples, the universe starts from a big bang at $t\simeq0.02\,\ell$, where $e^{A}\rightarrow0$ and $\phi\rightarrow+\infty$. This agrees with $t=\ell\sqrt{\epsilon}/(2\sqrt{\pi\kappa})$ found in section~\ref{sec:inflation}. The scalar field then follows \eqref{eq:twoendsphi} until $t\sim\ell/\sqrt{\kappa\epsilon}$,{and the slow-roll solution \eqref{eq:slowrollsol} after that, until it leaves the vicinity of the pair. As shown in figure~\ref{fig:numefolds}, the time at which this happens agrees with $t/\ell\simeq2\pi/\kappa\epsilon-\sqrt{\pi/\kappa\epsilon}$ within $2\ell$ for $0.002\le\epsilon\le0.2$.}

After the scalar field leaves the vicinity of the pair, the evolution depends on the potential away from the pair, and the two examples behave differently. In the cubic potential \eqref{eq:Vcubic}, the scalar field keeps rolling down to the region with $V<0$. The expansion stops, and the universe ends up in a big crunch within a time of $O(\ell)$. In the quartic potential \eqref{eq:Vquartic}, on the other hand, the scalar field falls into the minimum at $\phi=a-1$ and settles down there after damped oscillations. The universe keeps expanding and approaches dS$_3$ with a larger radius $\sqrt{12/11}\ell$. Therefore, in this case, the state $|\Psi\rangle$ prepared by the pair \eqref{eq:complexinterface} describes a universe which starts from a big bang, undergoes the slow-roll inflation, and then keeps expanding forever as a dS universe with a smaller cosmological constant.

\section{Complex wormholes connecting complex conjugate CFTs}
\label{sec:wormholes}

In section~\ref{sec:interface_holo}, CFT$_+$ and CFT$_-$ were placed on the two halves of a single plane, and the gravity dual was a complex bulk solution whose contour connects the two halves of one connected asymptotic boundary. In this section, we would like to consider the situation where the two CFTs live on two disconnected surfaces, i.e.
\begin{align}\label{eq:twosurfaces}
    \text{CFT$_+$ on $\Sigma$ and CFT$_-$ on another copy of $\Sigma$},
\end{align}
where $\Sigma$ is a closed surface. Similar to \eqref{eq:complexinterface}, this configuration is invariant under the exchange of the two surfaces combined with complex conjugation. On the CFT side, the two theories are decoupled, and the partition function is simply $\overline{Z_{{\rm CFT}_+}[\Sigma]\,Z_{{\rm CFT}_-}[\Sigma]}=\overline{|Z_{{\rm CFT}_+}[\Sigma]|^2}$, where the overline denotes the possible underlying ensemble average. On the gravity side, we can have both disconnected solutions and connected wormhole solutions interpolating between CFT$_+$ and CFT$_-$ on the two asymptotic boundaries. 
In the standard AdS/CFT, real Euclidean solutions connecting two hyperbolic $\Sigma$ were constructed in \cite{MM04}. 

The aim of this section is to construct such wormholes and to study their Lorentzian continuations. 
These solutions may or may not contribute to the GPI through saddle point approximations, which we do not aim to answer in this paper. Even when they contribute to the GPI, they are typically less dominant than the disconnected solutions.  
Different from section~\ref{sec:interface_holo}, we do not present a boundary quantum mechanical interpretation of these wormholes, but focus on the geometries themselves. 
However, in the next section \ref{sec:seed}, we will explain how to combine them with some other ingredients to give a concrete quantum mechanical boundary interpretation, and at the same time make the wormholes dominant over disconnected solutions.

As in section~\ref{sec:interface_holo}, we focus on 3D gravity and on the case where $\phi_\pm$ are close to their collision, i.e. $\epsilon$ is small. We take $\Sigma$ to have a constant curvature, and consider closed hyperbolic surfaces in section~\ref{sec:wormhyp}, flat tori in section~\ref{sec:wormflat} and the sphere in section~\ref{sec:wormsphere}. We will see that wormholes exist in the hyperbolic case and in the spherical case, while there is no wormhole in the flat case as long as $\epsilon$ is small. The Lorentzian continuations of the wormholes are closed universes which undergo the same slow-roll inflation as in section~\ref{sec:inflation}. In section~\ref{sec:puredS}, we comment on the limit $\epsilon\rightarrow0$, where the bulk theory becomes pure dS gravity, and explain why global dS$_3$ should not be regarded as a wormhole interpolating between CFT$_+$ and CFT$_-$ living on the two spacelike asymptotic infinities. The generalization to higher dimensions is straightforward and is summarized in appendix~\ref{app:generald}.

\subsection{Closed hyperbolic surfaces from cut and paste}
\label{sec:wormhyp}

Let us start with the case where $\Sigma$ is a closed hyperbolic surface. In this case, we do not need to solve the EOM again. The wormhole can be obtained from the bulk solution of section~\ref{sec:twoends} by a simple cut and paste.

Recall that the solution \eqref{eq:twoendsphi} and \eqref{eq:twoends} takes the form \eqref{eq:open}, where $A$ and $\phi$ depend only on $t$ and each constant-$t$ slice is a hyperbolic plane $\mathbb{H}^2$. The EOM \eqref{eq:openeom} know about $\mathbb{H}^2$ only through its curvature. Therefore, nothing changes if we replace $\mathbb{H}^2$ by a surface which is locally isometric to it. Let $\Gamma$ be a discrete group of isometries of $\mathbb{H}^2$ which acts freely. 
\begin{align}
    \Sigma_g\equiv\mathbb{H}^2/\Gamma
\end{align}
is a closed surface of genus $g\geq2$. In other words, we cut a fundamental domain of $\Gamma$, e.g. a geodesic polygon with $4g$ sides, out of $\mathbb{H}^2$, and paste its sides in pairs. Doing this on every slice of \eqref{eq:open}, we get
\begin{align}
    ds^2=-dt^2+e^{2A(t)}\,ds^2_{\Sigma_g},\qquad \phi=\phi(t),
    \label{eq:quotient}
\end{align}
where $ds^2_{\Sigma_g}$ is the metric on $\Sigma_g$ with constant curvature $-1$, whose area is $4\pi(g-1)$. With the same $\phi(t)$ and $A(t)$ given by \eqref{eq:twoendsphi} and \eqref{eq:twoends}, on the same contour \eqref{eq:curve}, this is again a solution of the EOM \eqref{eq:eom}. 

Let us see what the cut and paste does to the asymptotic boundary. In section~\ref{sec:twoends}, the two ends of the contour were the two half-planes $x_2\gtrless0$. Each of them is conformal to $\mathbb{H}^2$, and they are joined along the line $x_2=0$, which is the common asymptotic boundary of all the slices. After the cut and paste, the slices are closed and this line has disappeared. As a result, the two ends of the contour are now two disconnected copies of $\Sigma_g$. Since the boundary conditions \eqref{eq:ends} and \eqref{eq:nosource} are local on the slices, they are satisfied as before: $\phi\rightarrow\phi_+$ with $J_+=0$ at $v\rightarrow+\infty$, and $\phi\rightarrow\phi_-$ with $J_-=0$ at $v\rightarrow-\infty$. Therefore, \eqref{eq:quotient} is a wormhole interpolating between CFT$_+$ on $\Sigma_g$ and CFT$_-$ on another copy of $\Sigma_g$.

This is nothing but the same procedure as that produces the Euclidean wormholes of \cite{MM04} in standard AdS/CFT. The differences in our case are that the two sides are occupied by different CFTs which are complex conjugate to each other, and that the metric is complex along the contour. Another related setup is the AdS wormholes constructed in \cite{DILY26,MMM26}, where the bulk has a  real Euclidean AdS metric and an imaginary scalar field. These wormhole solutions are related to the interface CFT setup in \cite{KMNT25,HKMNT25,CG26} by cut and paste. 

\paragraph{Lorentzian continuation}~\par
The wormhole \eqref{eq:quotient} still has the symmetry \eqref{eq:symt}, which now exchanges the two asymptotic boundaries. Therefore, it admits a real Lorentzian continuation. For real $t>0$, \eqref{eq:quotient} describes a universe whose spatial slices are closed hyperbolic surfaces with area $4\pi(g-1)\,e^{2A(t)}$. Since it is locally identical to the universe studied in section~\ref{sec:inflation}, everything we found there applies. It starts from a big bang at $t=\ell\sqrt{\epsilon}/(2\sqrt{\pi\kappa})$, becomes a quasi dS universe, and undergoes slow-roll inflation with $N_{\rm slow}\simeq2\pi/(\kappa\,\epsilon)$ $e$-folds as in \eqref{eq:efolds}.

\paragraph{Another wormhole solution, disconnected solution and the on-shell actions}~\par
Note that \eqref{eq:twoendsphi} is in fact not the only wormhole solution satisfying these boundary conditions. In section~\ref{sec:twoends}, we have only considered one solution and regarded it as selected by the details of the junction condition at the interface. Now we need to also consider other solutions since the interface is absent. 

The boundary conditions fix the coefficient of the leading term of \eqref{eq:twoendsphi} only up to its sign, and the other sign gives
\begin{align}
    \phi(t)=a-2\left(\sqrt{\frac{\epsilon}{\pi\kappa}}+\frac{\gamma\,\epsilon}{\pi}\right)\left(1-e^{-2t/\ell}\right)^{-1}-\frac{\epsilon}{\pi}\log\left(e^{2t/\ell}-1\right)+O(\epsilon^{3/2}),
    \label{eq:twoends2}
\end{align}
with the same metric \eqref{eq:twoends}, on the same contour and with the same two ends. In its Lorentzian continuation, the scalar field starts below the collision point, at $\phi-a\simeq-2\sqrt{\epsilon/\pi\kappa}$, and rolls away from it without crossing the region between $\phi_+$ and $\phi_-$. Therefore, the slow roll lasts only for about $\sqrt{\pi/(\kappa\,\epsilon)}$ $e$-folds.

Let us then look at their on-shell actions. On shell, the Lagrangian in \eqref{eq:action} is $2V$, and \eqref{eq:openeom} gives $e^{2A}\,V=d(e^{2A}\dot A)/dt-1$. Therefore, the bulk action reduces to terms at the two cutoff surfaces and a term proportional to the difference of $t$ between them. Combining the former with $I_\partial$ and putting the cutoff at $A=A_{\rm cutoff}$ at the two ends,\footnote{Recall that $A$ is real at the two ends. This is essential here. On the lines $\operatorname{Im}t\rightarrow\mp n\pi\ell$ with a non-negative integer $n\neq1$, $e^{2A}$ is also positive and $\phi\rightarrow\phi_\pm$, but $A$ is not real, and \eqref{eq:actiont1} would differ by a multiple of $(g-1)\pi\ell/G_N$. See details in appendix~\ref{app:actions}.}
we find
\begin{align}
    {I_E=\frac{c_++c_-}{3}\,(g-1)\,A_{\rm cutoff}-\frac{(g-1)\,\pi\ell}{G_N}\pm\frac{\pi(g-1)}{3\,G_N}\;\kappa\,\ell\left(\frac{\epsilon}{\pi\kappa}\right)^{3/2}+\cdots,}
    \label{eq:actiont1}
\end{align}
The derivation is shown in appendix~\ref{app:actions}. Here, $\pm$ in the last term are for \eqref{eq:twoendsphi} and \eqref{eq:twoends2}, respectively. The first term is the only dependence on the cutoff, and it is nothing but the conformal anomaly of the pair. It vanishes at $\epsilon\rightarrow0$, in contrast to the Maldacena-Maoz wormhole in AdS$_3$ \cite{MM04}, whose action grows with the cutoff. The action difference between the two wormholes is 
\begin{align}
    \Delta I_{E,\Sigma_g,\rm{wormholes}}\simeq\frac{2\pi(g-1)}{3\,G_N}\;\kappa\,\ell\left(\frac{\epsilon}{\pi\kappa}\right)^{3/2}>0,
    \label{eq:actiondiff}
\end{align}
where the wormhole \eqref{eq:twoends2} has the smaller action.

Let us finally comment on the disconnected solutions. The geometry is just two complex handlebodies with $\phi=\phi_\pm$ and the complexified AdS radius $L_\pm$, as considered for dS$_3$ in \cite{CM12}. Near the asymptotic boundary, they take the form \eqref{eq:ends}, and the cutoff is imposed at a real $A=A_{\rm cutoff}$ as for the wormholes. 
For a real AdS radius $L$, the on-shell action of such a solution is $\frac{c}{3}\,(g-1)\,[A_c-\log L]$ \cite{MRW16}, which is the conformal anomaly. Replacing $L$ by $L_\pm$, we get the actions of the two disconnected pieces. At $\epsilon\rightarrow0$, we have $c_\pm\rightarrow\pm3i\ell/2G_N$ and $\log L_\pm\rightarrow\log\ell\pm i\pi/2$, so that their imaginary parts cancel, while their real parts add up to
\begin{align}
    I_{E,\Sigma_{g},\text{disconnected}} = \frac{(g-1)\pi\ell}{2G_N},
\end{align}
On the other hand, $\operatorname{Im}t_1\rightarrow-\pi\ell$ on the contour \eqref{eq:curve}, and \eqref{eq:actiont1} gives 
\begin{align}
    I_{E,\Sigma_{g},\text{wormhole}} = -\frac{(g-1)\pi\ell}{G_N},
\end{align}
for the wormholes. Therefore, the wormholes have the smaller action, and are exponentially enhanced compared with the disconnected solutions\footnote{Note that the same phenomenon appears for two Sachdev-Ye-Kitaev (SYK) models \cite{SY92} with complex conjugate coupling constants \cite{GG20}. At low temperature, the bulk dual is a Jackiw-Teitelboim AdS$_2$ wormhole supported by an imaginary scalar field, which has a smaller action compared to the disconnected solution. } if both of them contribute. As we will see in section~\ref{sec:wormsphere}, the opposite holds for the sphere.

\subsection{Flat tori and the absence of wormholes}
\label{sec:wormflat}

Let us then consider flat slices. From now on, we take $\Sigma$ to be a closed surface with constant curvature $k$, i.e. $\Sigma_g$ for $k=-1$, a flat torus $\mathbb{T}^2$ for $k=0$ and the unit sphere $\mathbb{S}^2$ for $k=+1$, and consider
\begin{align}
    ds^2=-dt^2+e^{2A(t)}\,ds^2_{\Sigma},\qquad \phi=\phi(t).
    \label{eq:kslices}
\end{align}
The EOM \eqref{eq:eom} become
\begin{align}
\ddot\phi+2\dot A\,\dot\phi+V'(\phi)=0,
\qquad
\dot A^2=-k\,e^{-2A}+\frac{\dot\phi^2}{4}+\frac{V(\phi)}{2}\,,
\qquad
\ddot A=k\,e^{-2A}-\frac{\dot\phi^2}{2}\,,
\label{eq:keom}
\end{align}
which reduce to \eqref{eq:openeom} for $k=-1$. The boundary conditions at the two ends are \eqref{eq:ends} and \eqref{eq:nosource}, with $\mathbb{H}^2$ replaced by $\Sigma$.

For $k=0$ and $\epsilon\rightarrow0$, \eqref{eq:keom} is solved by $e^{A}=e^{t/\ell}$ or $e^{A}=e^{-t/\ell}$, which are nothing but the expanding and the contracting flat slicings of dS$_3$. These are two different solutions, each of which has only one region where $e^{2A}\rightarrow+\infty$. In the hyperbolic case, on the other hand, the two such regions of $e^{A}=\ell\,\sinh(t/\ell)$, at $\operatorname{Re}t\rightarrow\pm\infty$, are connected through the neighborhood of the branch point $t=0$, where the curvature term in \eqref{eq:openeom} is important. 
For $k=0$ the curvature term is absent, and there is no such region. This remains true for small $\epsilon$. As long as $\phi$ stays close to $a$, $\dot A\simeq1/\ell$, and a solution of \eqref{eq:keom} with $k=0$ is a single-valued function of $A$, which is the sum of a solution of the slow-roll equation \eqref{eq:slowroll} and a term proportional to $e^{-2A}$. Its only region with $e^{2A}\rightarrow+\infty$ is an end only if the former is the constant $\phi_+$ or $\phi_-$. To have another end, $\dot A$ needs to change its sign, and $\dot A=0$ means $\dot\phi^2=-2V\simeq-4/\ell^2$ according to \eqref{eq:keom}. Therefore, a wormhole with flat slices cannot stay close to the collision point. If it exists, the scalar field makes an excursion of order one, and the solution depends on the details of the potential away from $\phi_\pm$.

In fact, a simple counting shows that such a solution cannot exist without fine-tuning of the potential. For $k=\pm1$, a solution which is real on the real axis is specified by two real numbers, $\phi$ and $\dot\phi$ on a slice, and $J_+=0$ gives two real conditions on them, while $J_-=0$ then follows from \eqref{eq:symt}. This is why we find isolated solutions in these cases. For $k=0$, a constant shift of $A$ is a symmetry of \eqref{eq:keom}, so that the real solutions have only one real parameter, and the two conditions cannot be satisfied in general.

As a result, for a generic potential there is no wormhole with flat slices interpolating between CFT$_+$ and CFT$_-$. Such wormholes may exist for fine-tuned potentials, and our arguments do not rule out solutions beyond the ansatz \eqref{eq:kslices}.

\subsection{Spheres and a bouncing universe}
\label{sec:wormsphere}

Let us finally consider the case where $\Sigma$ is the unit sphere $\mathbb{S}^2$, i.e. $k=+1$ in \eqref{eq:kslices} and \eqref{eq:keom}. At $\epsilon\rightarrow0$, the solution is
\begin{align}
    \phi=\phi_m,\qquad e^{A(t)}=\ell\,\cosh\frac{t}{\ell}\,,
    \label{eq:globaldS3}
\end{align}
which for real $t$ is nothing but global dS$_3$~\cite{SSV01}. 

Note that $k$ and $A$ appear in the EOM \eqref{eq:keom} only in the combination through $\dot{A}$, $\ddot{A}$ and $k\,e^{-2A}$. Therefore, a solution $(A(t),\phi(t))$ with $k=-1$ automatically gives a solution $(A(t)-i\pi/2,\phi(t))$ with $k=+1$. This suggests that we can obtain the solutions for the spherical case from \eqref{eq:twoendsphi}, \eqref{eq:twoends2} and \eqref{eq:twoends} by replacing $\sinh(t/\ell)$, $1-e^{-2t/\ell}$ and $e^{2t/\ell}-1$ with $\cosh(t/\ell)$, $1+e^{-2t/\ell}$ and $1+e^{2t/\ell}$, respectively, although looking for a contour satisfying the boundary condition stays a little bit nontrivial. 

\begin{figure}[ht]
\centering
\includegraphics[width=0.9\textwidth]{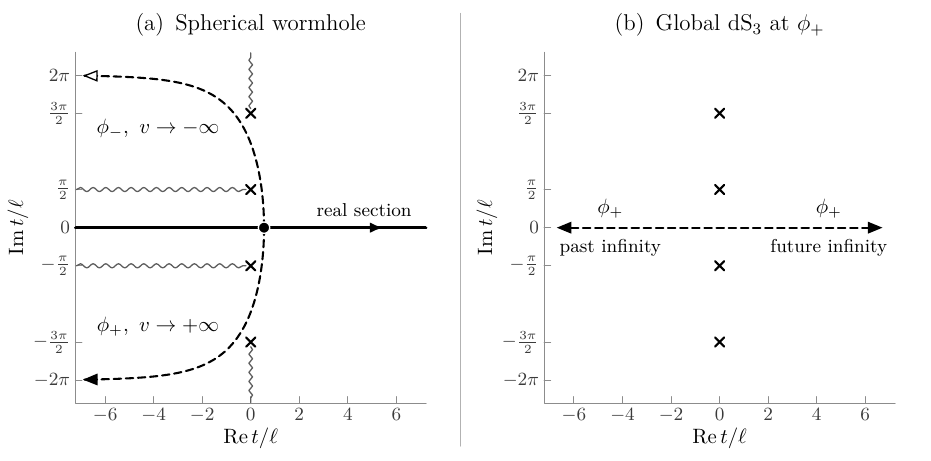}
\caption{The complex-$t$ plane for spherical slices. (a) The wormhole of section~\ref{sec:wormsphere}. Crosses are the points at which $e^{A}=0$ in \eqref{eq:globaldS3}, which are branch points of the solution at $\epsilon \rightarrow 0$, and wavy lines are cuts. The thick line is the real section, which is now the whole real axis. (b) Global dS$_3$ at $\phi_+$. The contour is the real axis. It runs through from the past infinity to the future infinity, and both ends are at $\phi_+$.}
\label{fig:wormholes}
\end{figure}

This is indeed the case, up to one important difference, which we explain below: for the same $\phi_\pm=a\pm i\epsilon$, $\epsilon$ in these formulas is replaced by $\epsilon/2$. We find that the pair
\begin{align}
    \phi(t)&=a+2\left(\pm\sqrt{\frac{\epsilon}{2\pi\kappa}}-\frac{\gamma\,\epsilon}{2\pi}\right)\left(1+e^{-2t/\ell}\right)^{-1}-\frac{\epsilon}{2\pi}\log\left(1+e^{2t/\ell}\right)+O(\epsilon^{3/2}),
    \label{eq:sphere}\\
    e^{2A(t)}&=\ell^2\left[\cosh^2\frac{t}{\ell}-\frac{\epsilon}{8\pi\kappa}\,\cosh\frac{2t}{\ell}\right]+O(\epsilon^{3/2}),
    \label{eq:spheremetric}
\end{align}
with either sign, gives a bulk solution on, e.g. the following contour
\begin{align}
    t(v)=\frac{\ell}{2}\log3-\ell\,(3\log\cosh\, v+2\pi i\,\tanh\, v).
\end{align}
{As shown in figure~\ref{fig:wormholes}(a), it crosses the imaginary axis between the branch points $t=\pm i\pi\ell/2$ and $t=\pm3i\pi\ell/2$,} and approaches the lines $\operatorname{Im}t=\mp2\pi\ell$ at $v\rightarrow\pm\infty$. {There, the logarithm tends to $\mp2\pi i$, since its argument goes once around the origin, and the term with $(1+e^{-2t/\ell})^{-1}$ in \eqref{eq:sphere} vanishes as $e^{-2A}\simeq e^{-\Delta_\pm A}$.} Therefore, $\phi\rightarrow a\pm i\epsilon=\phi_\pm$ {with $J_\pm=0$ in \eqref{eq:ends}, and} $A$ is real on these lines, as required there.

{Note that $\epsilon$ is replaced by $\epsilon/2$ because the contour goes around two branch points, $t=\pm i\pi\ell/2$, instead of only one, $t=0$, in the hyperbolic case. The logarithm then changes by $-4\pi i$ instead of $-2\pi i$ between the two ends, while $\phi$ changes by $\phi_+-\phi_-=2i\epsilon$ in both cases, so that its coefficient is $\epsilon/2\pi$ instead of $\epsilon/\pi$, and the} other coefficients in \eqref{eq:sphere} and \eqref{eq:spheremetric} follow from it as in \eqref{eq:twoendsphi} and \eqref{eq:twoends}.

\paragraph{Lorentzian continuation}~\par
The solution \eqref{eq:sphere} and \eqref{eq:spheremetric} has the symmetry \eqref{eq:symt} and is real for real $t$. Unlike the hyperbolic case, the Lorentzian continuation is defined on the whole real axis. It describes a closed universe which contracts, bounces at $t\simeq0$ with $e^{A}\simeq\ell$, and expands. 

For $t/\ell\ll-1$, the scalar field is at rest at the collision point, $\phi\simeq a$. The bounce displaces it, and for $t/\ell\gg1$, \eqref{eq:sphere} becomes
\begin{align}
    \phi\simeq a\pm\sqrt{\frac{2\,\epsilon}{\pi\kappa}}-\frac{\epsilon}{\pi}\left(\frac{t}{\ell}+\gamma\right){,\qquad \left(1\ll\frac{t}{\ell}\ll\frac{1}{\sqrt{\kappa\epsilon}}\right)}.
    \label{eq:sphereentry}
\end{align}
From here, the curvature term in \eqref{eq:keom} is negligible and $\phi$ is in the slow-roll regime \eqref{eq:slowroll}. For the upper sign, the scalar field starts above the collision point and crosses the region between $\phi_+$ and $\phi_-$, so that the universe inflates for $N_{\rm slow}\simeq2\pi/(\kappa\,\epsilon)$ $e$-folds as in \eqref{eq:efolds}. For the lower sign, it rolls away from the collision point, and the slow roll lasts only for about $\sqrt{2\pi/(\kappa\,\epsilon)}$ $e$-folds. 

Before the bounce, the time reverse of \eqref{eq:slowroll} applies. Here, the scalar field slowly climbs up the potential through the lower half of the region between $\phi_+$ and $\phi_-$, and arrives at rest at $\phi\simeq a$ after about $\pi/(\kappa\,\epsilon)$ $e$-folds of contraction, for both signs. What happens before this stage depends on the details of the potential away from $\phi_\pm$, and the universe may still start from a big bang in the far past. Here we have chosen the direction of time such that the two complex asymptotic boundaries lie at $\operatorname{Re}t\rightarrow-\infty$, as in the hyperbolic case. The opposite choice describes the same wormhole, with the direction of time in its Lorentzian continuation reversed.

\paragraph{Remarks on the on-shell actions}~\par
The two signs in \eqref{eq:sphere} give two wormholes with the same boundary conditions. { Their on-shell action is obtained in the same way as \eqref{eq:actiont1}, and we find
\begin{align}
    I_E=-\frac{c_++c_-}{3}\,A_{\rm cutoff}+\frac{2\pi\ell}{G_N}\mp\frac{\pi}{12\,G_N}\;\kappa\,\ell\left(\frac{2\,\epsilon}{\pi\kappa}\right)^{3/2}+\cdots,
    \label{eq:actionsphere}
\end{align}
as shown in appendix~\ref{app:actions}. The first term is again the conformal anomaly of the pair. The last term shows that} the action for the upper sign is smaller by
\begin{align}
    \frac{\pi}{6\,G_N}\;\kappa\,\ell\left(\frac{2\,\epsilon}{\pi\kappa}\right)^{3/2}.
    \label{eq:actiondiffsphere}
\end{align}
In contrast to \eqref{eq:actiondiff}, the wormhole with the longer slow-roll inflation has the smaller action here.

Let us also compare them with the disconnected solutions. Since the two spheres are disconnected, the same boundary conditions are also satisfied by a pair of no-boundary geometries~\cite{HH83}.At $\epsilon\rightarrow0$, the on-shell action of this pair is $-\pi\ell/(2G_N)$, i.e. minus the dS$_3$ entropy, while  \eqref{eq:actionsphere} gives $2\pi\ell/G_N$ for the wormholes. Therefore, the wormholes are exponentially suppressed compared with the disconnected solution, if both of them contribute. 

\subsection{Pure dS limit and global dS}
\label{sec:puredS}

So far, we have considered small but finite $\epsilon$. In both the hyperbolic case and the spherical case, CFT$_+$ and CFT$_-$ live on the two complex asymptotic infinities $t \pm i\pi\ell\rightarrow -\infty$, and the Lorentzian continuation live on the real axis of $t$. In this subsection, we comment on the limit $\epsilon\rightarrow0$, where the difference and the relation to the usual dS/CFT correspondence become transparent. 

In this limit, the CFT data on the two boundaries become \begin{align}
    V(\phi_\pm)\rightarrow\frac{2}{\ell^2}\,,\qquad L_\pm\rightarrow\pm i\,\ell,\qquad c_\pm\rightarrow\pm\frac{3i\,\ell}{2G_N}\,,\qquad \Delta_\pm\rightarrow2.
\end{align}
The scalar profile becomes trivial. The metrics \eqref{eq:twoends} and \eqref{eq:spheremetric} become
\begin{align}
    e^{A(t)}=\ell\,\sinh\frac{t}{\ell}\quad(k=-1),\qquad\qquad e^{A(t)}=\ell\,\cosh\frac{t}{\ell}\quad(k=+1),
    \label{eq:puredS}
\end{align}
which solve pure Einstein gravity with a positive cosmological constant. In this sense, the bulk theory becomes pure dS gravity.

\paragraph{Again, where do the two CFTs live?}~\par
As we have explained above, the two CFTs live at two complex asymptotic infinities $t \pm i\pi\ell\rightarrow -\infty$, but the situation can be confusing at the pure dS limit.

The wormholes of sections~\ref{sec:wormhyp} and~\ref{sec:wormsphere} survive in this limit as complex solutions of pure dS gravity: \eqref{eq:puredS} on their contours has two ends, with $L=+i\ell$ at one of them and $L=-i\ell$ at the other. Let us look at the lines on which the two ends lie, $\operatorname{Im}t=\mp\pi\ell$ for $\Sigma_g$ and $\operatorname{Im}t=\mp2\pi\ell$ for $\mathbb{S}^2$. Writing $t=-x\mp i\pi\ell$ and $t=-x\mp2\pi i\ell$, respectively, with real $x$, \eqref{eq:puredS} gives
\begin{align}\label{eq:pure_dS_limit}
    ds^2=-dx^2+\ell^2\,\sinh^2\frac{x}{\ell}\;ds^2_{\Sigma_g}\qquad\text{or}\qquad
    ds^2=-dx^2+\ell^2\,\cosh^2\frac{x}{\ell}\;ds^2_{\mathbb{S}^2},
\end{align}
which happens to be Lorentzian. 
This feature gives rise to two coincidences:
\begin{itemize}
    \item It looks as if both CFT$_+$ and CFT$_-$ lived on a future (or past) asymptotic boundary.
    \item Because of the invariance of \eqref{eq:pure_dS_limit} under $x\rightarrow x+2\pi i\ell$, which emerges at $\epsilon\rightarrow0$, it looks as if the ``future'' asymptotic boundary on which CFT$_+$ lives and the one on which CFT$_-$ lives were the same.
\end{itemize}
However, we would like to emphasize again that CFT$_+$ and CFT$_-$ live on two different complex asymptotic boundaries in our setup, which are separated by branch cuts for any finite $\epsilon$, while the real Lorentzian geometry lives on the real $t$ axis. For example, in the spherical case, the geometry on the real $t$ axis becomes global dS$_3$. It has two spacelike asymptotic infinities at $t\rightarrow\pm\infty$, but no CFT lives there, since the boundary conditions are not imposed there. In fact, at finite $\epsilon$, spacelike asymptotic infinities at $t\rightarrow\pm\infty$ may or may not exist, depending on the details of the theory such as the potential and the state.

Nevertheless, these two coincidences at $\epsilon\rightarrow0$ naturally explain several known facts about dS/CFT-type correspondences:
\begin{itemize}
    \item why the usual dS/CFT correspondence, in which a single CFT is placed on the future boundary \cite{Strominger01,Maldacena02}, works at the level where the bulk is treated as an effective field theory on a fixed curved background, e.g. in the computation of cosmological correlators;
    \item why the computation of such EFT correlators naturally pairs up complex conjugate data on the CFT side \cite{dPGK21};
    \item why hyperbolic-sliced pure dS$_3$ gravity admits a real nonunitary CFT$_2$ description living on its future boundary obtained by imposing a real constraint between a complex conjugate CFT pair \cite{CEM25}. 
\end{itemize}

From this point of view, our setup suggests that, in order to go beyond and treat dS holography on the same footing as AdS/CFT, one should place the pair CFT$_\pm$ on two complex asymptotic infinities. In fact, a future (or past) asymptotic infinity may not even exist when moving away from the special pure dS case.

\paragraph{Global dS$_3$ is not a wormhole between CFT$_+$ and CFT$_-$}~\par
Let us then consider an alternative question: if we want to regard a global dS$_3$ as a wormhole connecting the future infinity and the past infinity, what would be the two CFTs living on the two ends? Should they be complex conjugate pair CFT$_+$ and CFT$_-$, or two identical complex CFTs, e.g. two CFT$_+$. In the following, we show that the answer is the latter case and discuss its consequence. 

To see this, let us look at how the branches of $\sqrt g$ at the two ends of a contour are related. Along an arbitrary contour $t(v)$, the metric \eqref{eq:kslices} is $ds^2=-(dt/dv)^2dv^2+e^{2A}ds^2_\Sigma$, and hence
\begin{align}
    \sqrt{g}=\pm\,i\,\frac{dt}{dv}\;e^{2A}\sqrt{g_\Sigma}\,,
    \label{eq:sqrtgcontour}
\end{align}
where $g_\Sigma$ is the determinant of the metric on $\Sigma$. The sign is a choice, but it has to be the same along the whole contour, since $\sqrt g$ is continuous. In terms of $A$, with $dt=dA/\dot A$, the measure along the contour oriented toward increasing $v$ is $\sqrt g\,dv=\pm(i/\dot A)\,e^{2A}\sqrt{g_\Sigma}\,dA$. Near an end, on the other hand, $\sqrt g=L\,e^{2A}\sqrt{g_\Sigma}$, where $L$ is the complexified AdS radius determined by the boundary condition, and $A$ is oriented toward the asymptotic boundary. This orientation agrees with that of the contour at the end $v\rightarrow+\infty$, and is opposite at the end $v\rightarrow-\infty$. Therefore, we get 
\begin{align}
    L\,\big|_{v\rightarrow+\infty}=\pm\frac{i}{\dot A}\,,\qquad\qquad
    L\,\big|_{v\rightarrow-\infty}=\mp\frac{i}{\dot A}\,.
    \label{eq:branch}
\end{align}
Let us then see what happens if we choose $v$ to be the real $t$ axis running from $-\infty$ to $+\infty$, i.e. from the past infinity to the future infinity of global dS$_3$. Since $\dot{A}(t) = -\dot{A}(t)$ for real $t$, \eqref{eq:branch} gives the same $L$ at both ends. Therefore, if we want to regard global dS$_3$ as a wormhole interpolating between two CFTs at the past infinity and the future infinity, the two CFTs should be two identical complex CFTs, rather than complex conjugate CFTs. 

Our observation here is consistent with the proposals in \cite{CS23,FKMST26}, where a global dS in the bulk is related to two copies of identical complex nonunitary CFTs on the past and future asymptotic boundaries. Because of this feature, the global dS is naturally described by a transition matrix \cite{NTTTW20}, as done in \cite{FKMST26}, rather than an ordinary quantum state, whose preparation requires complex conjugate CFT pairs. 

    \label{eq:direct}

\section{Seed of the universe and Hilbert space}
\label{sec:seed}

In section~\ref{sec:reflection}, we have joined the two complex CFTs, CFT$_+$ and CFT$_-$, along an interface in a reflection-symmetric way such that they prepare an ordinary quantum state $\ket{\Psi}$ in a Hilbert space on the interface. In section~\ref{sec:wormholes}, we have considered CFT$_+$ and CFT$_-$ defined on two disconnected manifolds and studied complex wormhole solutions interpolating between them, without giving them any quantum state interpretation.

In this section, we propose a way to give the universes found in section~\ref{sec:wormholes} a quantum state interpretation in an ordinary Hilbert space. 
The proposal is to combine the complex conjugate pair CFT$_\pm$ with an ordinary quantum mechanical system, such as a unitary CFT, in a time-reflection symmetric way. With this combination, the pair prepares a nontrivial quantum state in the Hilbert space of the quantum system, and the information of the corresponding universe is encoded in this state.

In the following, we consider general complex conjugate CFT$_\pm$ pairs which are not restricted to that of type \eqref{eq:focus} or 2D. We first explain the general construction, and then explore the landscape of such constructions. We also comment on some interesting examples which are worth further study. 

Let us start by considering a pair of $d$-dimensional complex CFTs, CFT$_+$ and CFT$_-$, corresponding to a complex conjugate pair of critical points in a gravitational theory. They may or may not be of the type \eqref{eq:focus}, the nearly dS$_{d+1}$ case we have been focusing on so far. In particular, they can be two copies of a unitary CFT$_d$ corresponding to a real AdS$_{d+1}$ critical point.

We define CFT$_+$ and CFT$_-$ on two copies of a manifold $\Sigma$, which can be either closed or open. On the gravity side, there are disconnected solutions, and there may also be connected wormhole solutions such as those studied in section~\ref{sec:wormholes}. Typically, it is the disconnected solutions which dominate the GPI at this stage.

Let us then consider an ordinary quantum mechanical system, such as a unitary CFT or QFT, defined on a $p$-dimensional Euclidean manifold $M$ with a reflection symmetry. We regard the reflected direction as the Euclidean time $\tau$, and the surface fixed by the reflection as $\tau=0$.

We then couple the CFT$_\pm$ pair on $\Sigma\sqcup\Sigma$ to the quantum mechanical system on $M$ in a way which preserves the Euclidean time-reflection symmetry $\tau\rightarrow-\tau$ accompanied by complex conjugation. Thanks to this symmetry, the setup defines a nontrivial quantum state $\ket{\Psi}$ at $\tau=0$, living in the Hilbert space $\mathcal{H}$ of the quantum mechanical system, and the Euclidean partition function computes its norm $\braket{\Psi|\Psi}$. Besides, we can consider the corresponding Schwinger--Keldysh contour, which describes the unitary time evolution $e^{-iTH}\ket{\Psi}\in\mathcal{H}$, where $H$ is the Hamiltonian of the quantum mechanical system. 
Another important advantage for introducing such a coupling is, thanks to it, the connected wormhole solutions interpolating between CFT$_+$ and CFT$_-$ can now be amplified and dominate over the disconnected solutions in the GPI, such that the corresponding cosmology is encoded in $e^{-iTH}\ket{\Psi}\in\mathcal{H}$ at the leading order.

To be more concrete, let us look at some examples, from simple ones to more exotic ones.  

\subsection{Unitary holographic CFT sandwiched by \texorpdfstring{CFT$_\pm$}{CFT+-}}
\label{sec:holographic_sandwich}

The most straightforward case is to consider a unitary holographic CFT$_{p}$ with an AdS$_{p+1}$ dual sandwiched by the $d$-D CFT$_\pm$ pair. Let us describe several variations and see how they reduce to some familiar setups in special cases. 

\begin{figure}[!htb]
    \centering
    \includegraphics[width=.98\linewidth]{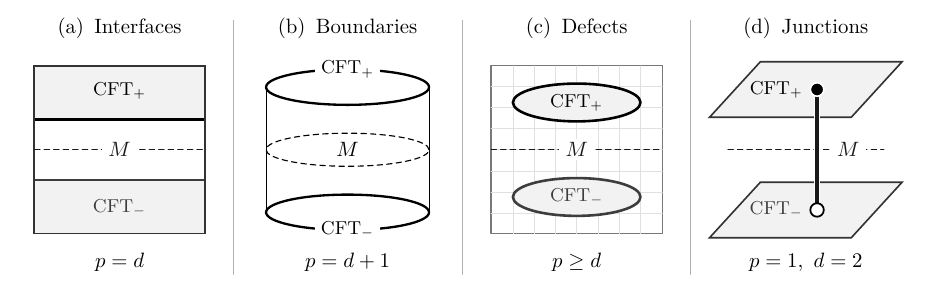}
    \caption{A sketch of different ways to the CFT$_\pm$ pair with a unitary CFT on $M$.}
    \label{fig:couplings}
\end{figure}

\paragraph{The $p=d$ case}~\par
Let us first consider the case that the dimension of the unitary CFT is the same as that of complex conjugate pair CFT$_\pm$. This can be realized by, for example, defining the unitary CFT on $M$ and the pair CFT$_\pm$ on $\Sigma\sqcup\Sigma$ such that $\partial M = \partial \Sigma \sqcup \partial \Sigma$, and then join them together along their boundaries. The setup \eqref{eq:complexinterface_tri} is one such example and \eqref{eq:complexinterface}, on which we focused on in section \ref{sec:interface_holo}, can be regarded as a limit of it. See figure~\ref{fig:couplings}(a) for a sketch.

The bulk dual is expected to be a geometry interpolating between the AdS$_{d+1}$ corresponding to the unitary CFT, and the $({d+1})$-D cosmology corresponding to CFT$_\pm$. In particular, if CFT$_\pm$ is of type \eqref{eq:focus}, the geometry should be an asymptotic AdS$_{d+1}$ with a dS$_{d+1}$ interior. Another simple case is when CFT$_\pm$ are two copies of another identical unitary CFTs with an AdS dual different from the AdS/CFT sandwiched by them. The bulk dual is an AdS bubble living inside an asymptotic AdS spacetime with a different radius, as studied in \cite{SvR20}.

\paragraph{The $p=d+1$ case}~\par
Let us then consider the case where the unitary CFT is one dimension higher than CFT$_\pm$. This can be realized by, for example, defining the unitary CFT on $M$ such that $\partial M = \Sigma \sqcup \Sigma$, and then put the CFT$_\pm$ on the two boundaries. See figure~\ref{fig:couplings}(b) for a sketch.
The bulk dual is expected to be an asymptotically AdS$_{d+2}$ with an $(d+1)$-D end-of-the-world (EOW) brane on which the cosmology corresponding to CFT$_\pm$ lives. 

The setup considered in \cite{HJW26} serves as a nontrivial example. In \cite{HJW26}, it is found that a dS$_2$ EOW brane inside a one-sided AdS$_3$ BTZ black hole is dual to a unitary holographic CFT$_2$ defined on a cylinder with complex conjugate nonunitary boundary conditions imposed on its two boundaries. Schematically, we can consider there are a pair of complex conjugate CFT$_1$ living on the two boundaries. Their microscopic realization stays unclear. However, given the correspondence \cite{MSY16} between AdS$_2$ gravity and the SYK model and our argument in section \ref{sec:complexcp}, a plausible guess is that one may get such a dS$_2$ cosmology from a complex conjugate pair of IR fixed points of the SYK model. Another possible route is to consider a complex conjugate pair of the fusion matrix product state recently constructed in \cite{RS26}. 

If CFT$_\pm$ are two copies of the same unitary CFT$_d$, this reduces to the familiar setup of \cite{HM13}, whose bulk dual is a one-sided AdS$_{d+2}$ black hole with an AdS$_{d+1}$ EOW brane. If CFT$_\pm$ are instead obtained from this CFT$_d$ by complex conjugate marginal deformations, it reduces to that of \cite{MNT26}, where the brane also carries a localized scalar field \cite{KSSTW23}.

\paragraph{The $p\geq d$ case}~\par
So far, we have considered coupling the complex conjugate pair CFT$_\pm$ at the boundary of $M$ on which the unitary holographic CFT is defined. However, we can also consider embedding CFT$_\pm$ as a complex conjugate pair of defects inside $M$, as long as $p\geq d$. 
See figure~\ref{fig:couplings}(c) for a sketch.
The holographic dual is expected to be an asymptotic AdS$_{p+1}$ with a $(d+1)$-D brane inside, on which the cosmology corresponding to CFT$_\pm$ lives. 

\paragraph{General junctions including the $p < d$ case}~\par
In all the constructions described above, we coupled the CFT$_\pm$ pair to the unitary CFT such that the resulting theory is still a QFT defined on a Euclidean manifold. The resulting theories were interface CFTs, boundary CFTs and defect CFTs. However, it is not necessary for the interaction between the CFT$_\pm$ and the unitary CFT to be introduced in this way. For example, we can introduce junctions between $\Sigma \sqcup \Sigma$ and $M$ in a way such that the resulting Euclidean geometry is not a manifold, as sketched in figure~\ref{fig:couplings}(d). This allows us to consider general $p$, including the $p<d$ cases. 
The bulk dual is expected to be a $(d+1)$-D cosmology connected to an asymptotically AdS$_{p+1}$ region. 
Moreover, we can also introduce the interaction in an abstract way rather than through a geometrical junction.

\paragraph{Modification and amplification of the wormhole geometries}~\par
Let us finally comment on how the coupling to the unitary CFT affects the wormholes interpolating between CFT$_\pm$. Since CFT$_\pm$ are no longer decoupled from each other, the shape of a wormhole is in general modified. More importantly, the dominance between the wormhole solutions and the disconnected solutions can be exchanged, and wormhole solutions which do not exist before the coupling may exist after it. An example with a complex conjugate pair is the setup of \cite{HJW26} discussed above, where there are a connected solution, in which a single dS$_2$ brane wormhole connects the two boundaries, and a disconnected one. The former dominates when the two 1D CFT$_\pm$ are coupled through a unitary CFT$_2$ defined on a cylinder, which is sufficiently short.

\subsection{General quantum systems sandwiched by \texorpdfstring{CFT$_\pm$}{CFT+-}} \label{sec:nonholo_sandwich}

In section \ref{sec:holographic_sandwich}, we have described various setups constructed by sandwiching a holographic CFT by the CFT$_\pm$ pair. These setups accommodate the cosmology corresponding to the CFT$_\pm$ in an AdS/CFT Hilbert space.  

The sandwiched CFT, however, does not need to be a holographic one. It can be any unitary quantum mechanical system, and still accommodate the cosmology corresponding to the CFT$_\pm$ in its Hilbert space. 

Therefore, we can replace the holographic CFT in each setup discussed in the previous subsection with a non-holographic quantum mechanical system. In this section, we discuss the interpretations of these setups on the gravity side. 

When the quantum mechanical system is not holographic, only CFT$_\pm$ have a gravity dual. Therefore, in each setup of section~\ref{sec:holographic_sandwich}, the asymptotically AdS$_{p+1}$ region is absent, and the $(d+1)$-D cosmology is directly coupled to a non-gravitational system at its asymptotic boundary $\Sigma\sqcup\Sigma$. For example, for a coupling of the form $\int_\Sigma J_\pm[\chi]\,\mathcal{O}$ on the two copies of $\Sigma$, where $\chi$ denotes the degrees of freedom of the quantum mechanical system, the dictionary \eqref{eq:GKPW} gives
\begin{align}
    \braket{\Psi|\Psi}=\int D\chi\;e^{-I_M[\chi]}\;Z_{\rm grav}\big[J_+[\chi],J_-[\chi]\big],
    \label{eq:hybrid}
\end{align}
where $I_M$ is the Euclidean action of the quantum mechanical system, and $Z_{\rm grav}[J_+,J_-]$ is the GPI with the sources $J_\pm$ in \eqref{eq:ends}, including both the disconnected solutions and the wormholes. In other words, the quantum mechanical system provides dynamical boundary conditions for the cosmology, which replace \eqref{eq:nosource}.

From this point of view, $\ket{\Psi}$ is a state of a non-gravitational system prepared by a GPI, and a wormhole interpolating between CFT$_+$ and CFT$_-$ connects its bra and its ket. 
In this sense, it is a general co-dimension generalization of the bra-ket wormholes considered in \cite{CGM20}, where the $p=d+1$ was considered.  
For the case where CFT$_\pm$ are two copies of the same unitary holographic CFT, such a setup was proposed in \cite{vR20}, and further studied in \cite{ASSR22}, where the cosmology obtained from a real Euclidean wormhole is encoded in a wave function in the Hilbert space of auxiliary degrees of freedom. 

\paragraph{More general constructions}~\par
So far, we have defined the quantum mechanical system on a Euclidean manifold $M$, and used the reflection $\tau\rightarrow-\tau$ of $M$. However, the construction does not really rely on such a geometric structure. What we need is only a Hilbert space $\mathcal{H}$ with a Hamiltonian $H$, and a rule which relates the states in $\mathcal{H}$ to the sources of CFT$_\pm$. For example, given a family of states $\ket{\chi}\in\mathcal{H}$ and a source $J_\chi$ for each of them, we can define
\begin{align}
    \ket{\Psi}=\int d\chi\;Z_{{\rm CFT}_-}[J_\chi]\,\ket{\chi},
    \qquad
    \braket{\Psi|\Psi}=\int d\chi'\,d\chi\;\braket{\chi'|\chi}\;Z_{\rm grav}\big[J_{\chi'}^*,J_\chi\big],
    \label{eq:abstract}
\end{align}
i.e. $\ket{\Psi}$ is a state whose wave function is the partition function of CFT$_-$ on $\Sigma$ as a function of its sources. Since CFT$_+$ is the complex conjugate of CFT$_-$, $\bra{\Psi}$ is given in the same way by CFT$_+$ with the sources $J_\chi^*$, and the reflection combined with complex conjugation is replaced by the Hermitian conjugation in $\mathcal{H}$. The setups considered so far are the special case where the overlaps $\braket{\chi'|\chi}$ are given by a Euclidean path integral on $M$, for which \eqref{eq:abstract} reduces to \eqref{eq:hybrid}. In this way, the cosmology can also be accommodated in quantum mechanical systems which are not defined on a manifold, such as spin systems with a finite-dimensional Hilbert space.

\subsection{Different encodings of the same seed of the universe}
Let us finally comment on the roles played by the pair CFT$_\pm$ and by the quantum mechanical system. In all the setups discussed in this section, the cosmology comes from the pair CFT$_\pm$, regardless of the choice of the quantum mechanical system. The pair is where the cosmology lives, and at the same time it is what we use to prepare a quantum state in the Hilbert space $\mathcal{H}$. In this sense, we would like to call the pair CFT$_\pm$ the seed of the universe. The seed is expected to encode the complete information about the gravitational sector, in the same way as a holographic CFT does in AdS/CFT, although it does not describe an ordinary quantum system by itself. The state $e^{-iTH}\ket{\Psi}\in\mathcal{H}$ plays a complementary role. It provides an ordinary quantum mechanical setting in which one can ask how the cosmology is reconstructed, in analogy with the bulk reconstruction in AdS/CFT. For example, in \cite{CGM20}, the closed universe lies in the entanglement wedge of the non-gravitational region.

\begin{figure}[!htb]
    \centering
    \includegraphics[width=.93\linewidth]{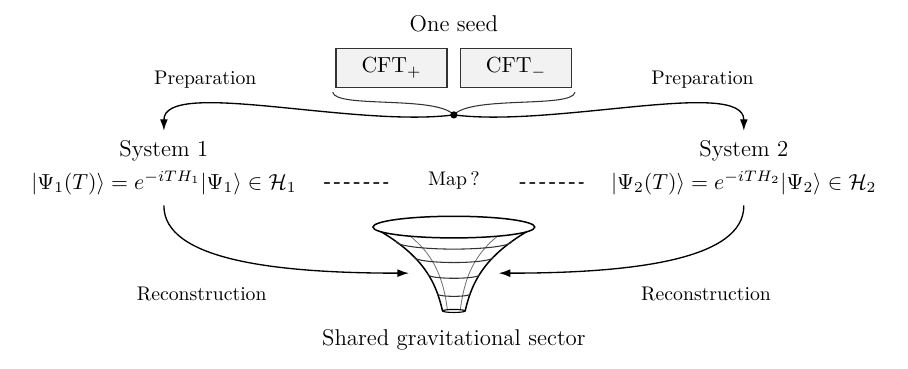}
    \caption{Two encodings of one seed. Coupling the same CFT$_\m$ pair to two quantum systems prepares states in different Hilbert spaces. If the wormhole dominates both preparations, the states are expected to encode a common gravitational sector. }
    \label{fig:encodings}
\end{figure}

Note that the same seed can be coupled to infinitely many different quantum mechanical systems, holographic or not, as we have seen in sections~\ref{sec:holographic_sandwich} and~\ref{sec:nonholo_sandwich}. Each of them gives a state in a different Hilbert space, evolving under a different Hamiltonian. As long as the wormhole solutions dominate, we expect all of them to encode a common gravitational sector, i.e. the one specified by the seed. We call them different encodings of the seed, as sketched in figure~\ref{fig:encodings}.

This raises a natural question: how can we translate the shared gravitational information between different encodings? More precisely, when the same seed prepares $\ket{\Psi_1}\in\mathcal{H}_1$ and $\ket{\Psi_2}\in\mathcal{H}_2$ in two different quantum mechanical systems, is there a map between the two which relates their descriptions of the cosmology? It would be interesting to characterize the different encodings and to construct such maps with tools of quantum information theory, such as quantum error correction, which plays a central role in the bulk reconstruction in AdS/CFT \cite{ADH14,Harlow16}. We leave this as a future problem.

\section{Conclusion and discussion}
\label{sec:discussion}

In this paper, we argued that dS holography with a standard quantum mechanical interpretation arises from a complex conjugate pair of nonunitary CFTs, CFT$_\pm$, combined in a time-reflection symmetric way. Such pairs are dual to complex conjugate pairs of critical points of the scalar potential, and we focused on the pairs \eqref{eq:focus} at which the potential is nearly real and positive. In section~\ref{sec:hypothesis} and appendix~\ref{app:flows}, we showed that such a pair can be IR fixed points of holographic RG flows from an AdS vacuum. As explained in section~\ref{sec:reflection}, turning on these couplings on the two sides of a time reflection prepares a standard quantum state, although neither CFT$_+$ nor CFT$_-$ is unitary. 
As the most simple example, we considered the interface CFT joining CFT$_+$ and CFT$_-$, and constructed the gravity dual of it. It turns out to be a complex solution whose Lorentzian continuation is a universe starting from a big bang and undergoes a slow-roll inflation with $N_{\rm slow}\simeq2\pi/|\operatorname{Im}\Delta_\pm|$ $e$-folds \eqref{eq:efolds}. The CFT$_\pm$ pair enters as the boundary conditions at complex asymptotic infinities, and the real time evolution after the inflation depends on the potential, as studied in section~\ref{sec:numerical_cosmo}. In section~\ref{sec:wormholes}, we considered CFT$\pm$ living on two disconnected surfaces and constructed complex wormholes interpolating between them, for hyperbolic surfaces and the sphere. Finally, in section~\ref{sec:seed}, we explained how to accommodate these cosmologies in the Hilbert space of a generic quantum mechanical system by coupling the pair of CFTs, i.e. the seed of the universe, to it. In the following, we discuss some other implications of our results and future directions.

\paragraph{How can a dS region appear in the IR of AdS?}
It may look strange that a dS-like region \eqref{eq:dSlike} appears in the IR of a holographic RG flow departing from an AdS vacuum, since the potential at an IR fixed point should be lower than that at the UV fixed point under the usual AdS/CFT logic. This is true for a real flow, and the corresponding statement is nothing but the holographic $c$-theorem \cite{FGPW99}. 
See \cite{KT19,KMR25} for more general results on the absence of regular real solutions interpolating between an AdS boundary and a dS interior. However, once we regard the dS region as a complex critical point, at which the cosmological constant has a small imaginary part as in \eqref{eq:focus}, there is no such obstruction. Along a flow with a complex coupling, the scalar field is complex and so is the right-hand side. Therefore, the phase of $L(A)$ changes along the flow, and $L(A)$ can go from $L_{\rm UV}>0$ to $L_\pm\simeq\pm i\ell$. On the bulk side, the averaged null energy condition is violated in the complex domain wall solution, which is fine since it does not describe a physical state. A physical state is prepared by pairing up complex conjugate CFTs as considered in the main text, which does not describe an RG flow. See also \cite{FHKT26,BFHM26,ADGP26}, where the scalar field is continued to imaginary values and an IR dS region appear in asymptotically AdS dual to a non-Hermitian theory, which aligns the argument here.

\paragraph{Initial condition problem of inflation}
The inflation scenario \cite{Starobinsky80,Guth80,Sato81} plays a crucial role in modern cosmology. The slow-roll inflation scenario \cite{Linde81,AS82} is an especially widely used version since it provides a mechanism to exit the inflation era. However, the question of how to enter a slow-roll inflation remains open. Surprisingly, our model provides a natural starting point of slow-roll inflation. The slow-roll inflation in our model happens near an inflection point of the potential. Similar features appear in supersymmetric models \cite{HRR84} and in string theory models of inflation \cite{BDKMS07,KP07,BDKM07}. Such a short nearly flat region close to the inflection point can trigger a sufficiently long-lasting inflation, but the initial condition for entering this region needs to be fine-tuned, simply because the inflaton will exit this region rapidly if it enters with a large velocity. This is known as the overshoot problem. In our model, the initial condition is automatically determined by the pair of complex CFTs living at the complex asymptotic infinities, so the overshoot problem does not occur. Our results are also in line with the expectation of \cite{Strominger01-2}, with a more explicit mechanism. Note, however, that this rephrases the initial condition problem as the question of why such a pair should be considered, to which we come back below.

\paragraph{Relation to dS/CFT}
The mechanism introduced in this paper allows one to describe a dS spacetime as a quantum state and its unitary time evolution of an ordinary quantum system. The key is that we should consider complex conjugate pairs of CFTs, and that the holographic screen is placed at a complex asymptotic infinity rather than at the spacelike asymptotic infinity as in the usual dS/CFT \cite{Strominger01, Maldacena02}. An interesting point is that, in the limit $\epsilon \rightarrow 0$ where the bulk theory becomes pure dS Einstein gravity, it looks as if both CFT$_+$ and CFT$_-$ lived at one and the same spacelike asymptotic infinity of dS, as we have seen in section~\ref{sec:puredS}.
This coincidence explains why the usual dS/CFT, in which a single CFT is placed there, works at the level where the bulk is treated as an effective field theory on a fixed curved background, e.g. in the computation of cosmological correlators. It also explains why complex conjugate pairs of data appear on the CFT side in such computations \cite{dPGK21} and in pure dS$_3$ gravity \cite{CEM25}.
However, the distinction between the complex asymptotic infinity and the spacelike asymptotic infinity becomes important once the theory deviates from pure Einstein gravity. For example, in the slow-roll inflation cases studied in the main text, they are totally different. CFT$_+$ and CFT$_-$ live at two different complex asymptotic infinities, separated by branch cuts in the complex-$t$ plane, while the Lorentzian continuation leaves the quasi dS regime after the slow roll, and may even end up in a big crunch, in which case it has no spacelike asymptotic infinity at all.

\paragraph{Is global dS physical?}
As we have seen in section~\ref{sec:puredS}, if one wants to associate a global dS with two CFTs living on its past and future asymptotic infinity, they will be two identical complex CFTs rather than complex conjugate CFTs. This is consistent to \cite{CS23,CHMR26}, and a transition matrix \cite{NTTTW20} is naturally associated to such a configuration, rather than with a quantum state, which requires a complex conjugate pair. Note, however, that this does not mean that the geometry of global dS$_3$ itself is unphysical: it appears as the Lorentzian continuation of the spherical wormhole in section~\ref{sec:wormsphere} at $\epsilon\rightarrow0$. 
It would be interesting to understand whether such a configuration contributes to the GPI, and if so, when it dominates. 

\paragraph{Seed of the universe}
In AdS/CFT, the holographic CFT is an ordinary quantum system by itself. In our construction, on the other hand, the seed CFT$_\pm$ does not describe an ordinary quantum system, and the Hilbert space is supplied by the quantum mechanical system to which it is coupled. As a result, the same seed admits infinitely many encodings, and how to translate between them is an open question, as discussed in section~\ref{sec:seed}. Another important future problem is to realize the seeds studied in sections~\ref{sec:interface_holo} and~\ref{sec:wormholes} in the explicit setups of section~\ref{sec:seed}, and to find the conditions under which the wormholes dominate over the disconnected solutions as in the example of \cite{HJW26}, such that the cosmology is encoded in the state at the leading order.

\paragraph{Which cosmology is preferred?} In section~\ref{sec:seed}, we fixed the seed and coupled it to different quantum mechanical systems. Conversely, we can fix the quantum mechanical system and couple it to different seeds, e.g. two different complex conjugate pairs of CFTs. As clear from the expression of the general abstract construction \eqref{eq:abstract}, 
they prepare two states $\ket{\Psi_1}$ and $\ket{\Psi_2}$ in the same Hilbert space $\mathcal{H}$, with $\braket{\Psi_i|\Psi_i}\simeq e^{-I_i}$, where $I_i$ is the on-shell action of the dominant solution for each seed. When the two seeds compete in the same GPI, e.g. when they appear as different IR fixed points of the same unitary theory as in section~\ref{sec:hypothesis}, the seed with the smaller $I_i$ dominates. In this way, we can ask which cosmology is preferred as a question about quantum states in an ordinary Hilbert space. Note that such a comparison already appears for a single seed: the wormholes in section~\ref{sec:wormholes} with different lengths of slow-roll inflation have different on-shell actions \eqref{eq:actiondiff} and \eqref{eq:actiondiffsphere}. It would be interesting to study whether this can tell us why a particular seed, and hence a particular initial condition of inflation, should be considered. Another interesting aspect of this viewpoint is that we can in principle associate a Hilbert space structure with the landscape of holographic theories. Each seed is identified with a state in $\mathcal{H}$, and \eqref{eq:abstract} also gives the overlap $\braket{\Psi_1|\Psi_2}$ between two different seeds, with CFT$_+$ taken from one seed and CFT$_-$ from the other. This might be useful for studying gravity from the perspective of families of CFTs \cite{Perlmutter26}.

\paragraph{Towards top-down constructions}
The analysis in this paper is bottom-up, but it provides a clear guide on how to look for top-down realizations of dS holography in string theory. First of all, in our setup, what is needed is not a dS vacuum, whose existence in string theory is under debate \cite{BCMV21}, especially in the context of the swampland program, but a complex conjugate pair of critical points in the landscape. As mentioned in section~\ref{sec:realcomplex}, such pairs should typically exist and outnumber AdS vacua, although it remains open whether the real parts of their potential energy are subject to further, yet unknown, constraints. More concretely, one can start with a top-down example of AdS/CFT, and look for its complex IR fixed points under RG flows, or for nontrivial complex nonunitary boundary conditions as suggested by \cite{HJW26}. Then, one can try to figure out how to combine them into complex conjugate pairs, which are expected to give nontrivial cosmologies, including dS ones, as suggested by our setup.


\section*{Acknowledgements}
I am grateful to Carolina Figueiredo, Daniel Jafferis, Shinsei Ryu, Stephen Shenker, Dam Thanh Son, Andrew Strominger and Brian Swingle for helpful discussions and comments. I am supported by the Society of Fellows at Harvard University. This work benefited from ChatGPT and Claude. 

\appendix

\section{RG flows from real \texorpdfstring{AdS$_3$}{AdS3} to complex critical points}
\label{app:flows}

In this appendix, we present an explicit potential with a real AdS$_3$ critical point and a pair of complex critical points of the type \eqref{eq:focus}, and we construct the holographic RG flows that connect them. We will firstly write down the EOM in appendix \ref{app:flowequation}, then show the potential and the domain wall solution corresponding to the RG flow, and see what happens toward the collision of the pair in \ref{app:potential}. In appendix~\ref{app:realdS} we follow the example to the other side of the collision, where the flows end on a real critical point with $V>0$. 

\subsection{Flow equations}
\label{app:flowequation}

For the domain wall ansatz \eqref{eq:dw}, the EOM \eqref{eq:eom} become
\begin{align}
    \phi''+2A'\phi'&=V'(\phi),
    &
    2A''&=-\phi'^2,
    &
    2A'^2&=\frac12\,\phi'^2-V(\phi),
    \label{eq:dweom}
\end{align}
where primes on $\phi$ and $A$ are derivatives with respect to $r$. With $A$ as the independent variable and $p\equiv d\phi/dA$, they are equivalent to
\begin{align}
    \frac{dp}{dA}=\frac12\left(p^2-4\right)\left(p+\frac{V'(\phi)}{V(\phi)}\right),
    \qquad
    L(A)^2=\frac{p^2-4}{2\,V(\phi)}\,,
    \label{eq:flowA}
\end{align}
with $L(A)$ the function in \eqref{eq:metricA}, whose sign follows by continuity from $L_{\rm UV}>0$. A critical point of $V$ becomes a fixed point with $p=0$, near which $\phi-\phi_c$ is a combination of $e^{(\Delta-2)A}$ and $e^{-\Delta A}$, where $\Delta$ is the dimension explained below \eqref{eq:GKPW}. The equations \eqref{eq:flowA} imply
\begin{align}
    \frac{d\ln L}{dA}=\frac{p^2}{2}\,,
    \label{eq:Lrun}
\end{align}
which for real flows is the monotonicity of the holographic $c$-function~\cite{FGPW99}. For complex flows, its imaginary part gives the rate at which the phase of $L(A)$ changes.

\subsection{The example}
\label{app:potential}
We take the potential
\begin{align}
    V(\phi)=-2\left(1-\phi+0.325\,\phi^2-0.0346\,\phi^3\right)
    \exp\left(0.4\,\phi^2+\phi\right).
    \label{eq:Vgc}
\end{align}
It is an entire function of $\phi$ and is real on the real axis. Its critical points are computed numerically and listed in the following table, including the UV point $\phi=0$, a real AdS minimum $b$, and a pair $\phi_\pm$ of the type \eqref{eq:focus}, with $\epsilon=0.0358$ and $\delta=0.00151$. The complexified AdS radius $L$ and the dimension $\Delta$ of the dual CFT operator are also shown.
\begin{table}[ht]
    \centering
    \begin{tabular}{lcccc}
        \hline
        & $\phi$ & $V$ & $\Delta$ & $L/L_{\rm UV}$\\
        \hline
        UV & $0$ & $-2$ & $1.316$ & $1$\\
        $b$ & $1.4526$ & $-2.5272$ & $2.807$ & $0.8896$\\
        $\phi_\pm$ & $3.3452\pm0.0358\,i$ & $17.6931\pm0.0266\,i$
        & $3.170\mp1.608\,i$ & $0.0003\pm0.3362\,i$\\
        \hline
    \end{tabular}
\end{table}

\begin{figure}[!htb]
    \centering
    \includegraphics[width=\textwidth]{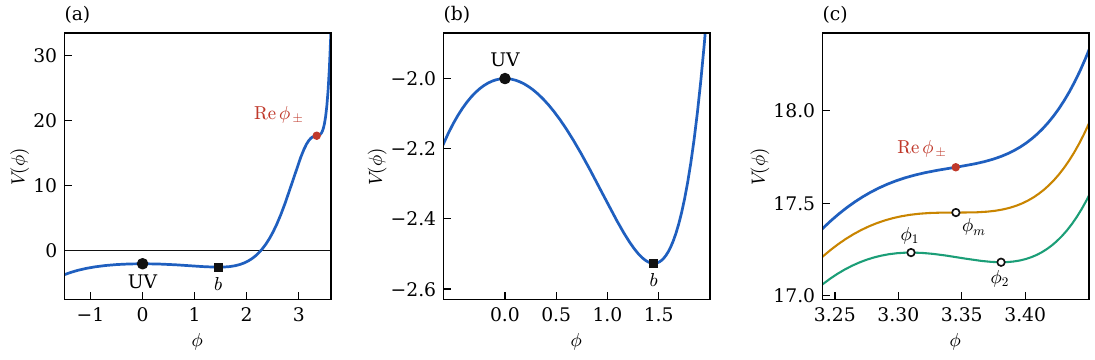}
    \caption{The potential \eqref{eq:Vgc} on the real axis. (a) shows it in a large range. The black dot is the UV point, the square is the real AdS critical point $b$, and the red dot marks $\operatorname{Re}\phi_\pm$. (b) shows an enlargement of the region of the two real AdS critical points. (c) shows an enlargement of the region around $\operatorname{Re}\phi_\pm$. On the real axis, the potential has no critical point, but an inflection point with a small positive slope. The middle curve is the potential with the coefficient of $\phi^3$ at its value at the merger, where the pair becomes the double critical point $\phi_m$, and the lower curve is the potential of appendix~\ref{app:realdS}, with the two real critical points $\phi_1$ and $\phi_2$.}
    \label{fig:potential}
\end{figure}

The potential is unbounded below for $\phi\to-\infty$. See figure \ref{fig:potential} for a plot of it on the real axis. The pair results from a collision in the sense explained in section \ref{sec:realcomplex}. More precisely, the pair merges on the real axis, at $\phi_m=3.345$, when the coefficient of $\phi^3$ is dialed up. Note that $\kappa\simeq100$ here, so that $\kappa\epsilon=3.59$ is not small and $\Delta_\pm$ is not close to $2$. We come back to such a regime in appendix~\ref{app:potential}.

A holographic RG flow that is regular in the infrared leaves $\phi_+$ as $\phi-\phi_+=\rho\,e^{i\alpha}\,e^{(\Delta_+-2)A}$. Up to a shift of $A$, these flows form a one-parameter family, labeled by the phase $\alpha$. We integrated \eqref{eq:flowA} numerically from the neighborhood of $\phi_+$ toward the UV for many values of $\alpha$, and read off the phase $\theta=\arg\lambda$ of the coupling of each flow that reaches the UV point.

\begin{figure}[!htb]
    \centering
    \includegraphics[width=\textwidth]{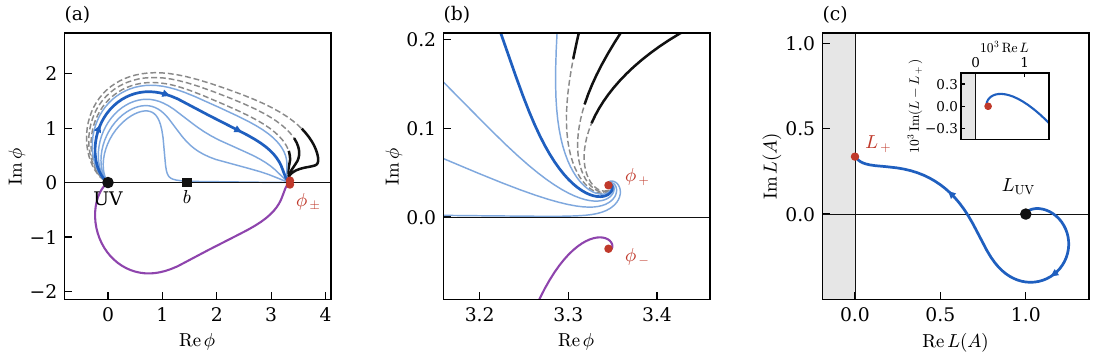}
    \caption{Holographic RG flows from a real AdS$_3$ critical point to a complex critical point, for the potential \eqref{eq:Vgc}. (a) Flows in the complex $\phi$-plane from the UV point $\phi=0$ to $\phi_+=3.345+0.036\,i$. The thick curve has $\arg\lambda=148.0^\circ$, and arrows point toward the IR. On all these flows, $L(A)\rightarrow L_+$. On the thick curve and on the thin solid curves ($\arg\lambda$ between $129.6^\circ$ and $152.4^\circ$), the condition \eqref{eq:allowable} holds as well. On the dashed curves ($\arg\lambda$ between $154.0^\circ$ and $159.7^\circ$) it does not, and $\operatorname{Re}L(A)<0$ on the parts drawn in black. The purple curve is the complex conjugate of the thick one and ends on $\phi_-$. The square marks the real AdS$_3$ critical point $b$. (b) Enlargement of the region around $\phi_\pm$. (c) $L(A)$ along the thick flow, from $L_{\rm UV}=1$ to $L_+=0.0003+0.3362\,i$. The region $\operatorname{Re}L<0$ is shaded, and the inset shows the neighborhood of $L_+$.}
    \label{fig:flow}
\end{figure}

For $129.5^\circ<\theta<159.7^\circ$ there is a flow that stays in the upper half-plane. See figure~\ref{fig:flow}. On all of these flows, $L(A)\rightarrow L_+$ in the IR, so that the branch choice \eqref{eq:rule} holds at both ends. On these flows, the condition \eqref{eq:allowable} holds for $\theta<152.4^\circ$. It fails on those of our scan with $\theta>152.5^\circ$, where $L(A)^2$ crosses the negative real axis twice as the flow approaches the complex IR fixed point $\phi = \phi_+$. The other flows of our scan that reach the UV point cross the real axis close to the pair, and arrive at the UV point with a negative phase: for each $\theta$ in the window above there is one with phase $-\theta$, on which $L(A)\rightarrow-L_+$ in the IR. Note that the complex conjugate of such a flow has a coupling with phase $+\theta$ and ends on $\phi_-$ with $L(A)\rightarrow-L_-$. Therefore, for a coupling with phase $\theta$ in the window above, there is a second solution that is regular in the infrared, which ends on $\phi_-$ and violates \eqref{eq:rule} there.

Note that these are not the only solutions with a given coupling \cite{KP16}. Since the equations \eqref{eq:flowA} do not contain $A$ explicitly, the real flow from the UV point to $b$, evaluated on a line $\operatorname{Im}A={\rm const}$, is again a solution with real $A$, whose coupling is rotated by a phase proportional to $\operatorname{Im}A$. In this way, we obtain a flow that ends on $b$ for every $|\theta|<152.4^\circ$. On these flows, $L(A)$ tends to the AdS radius of $b$, and \eqref{eq:allowable} holds on all of them that we computed. Let us compare such a flow with the flow to $\phi_+$. For a flow which behaves as $\phi\simeq\lambda\,e^{-(2-\Delta_{\rm UV})A}+\beta\,e^{-\Delta_{\rm UV}A}$ in the UV, the on-shell action is
\begin{align}
    I_E=-\frac{{\rm Vol}}{16\pi G_N L_{\rm UV}}\,(\Delta_{\rm UV}-1)(2-\Delta_{\rm UV})\,\lambda\,\beta,
    \label{eq:onshell}
\end{align}
where ${\rm Vol}$ is the volume of the $(x_1,x_2)$ plane, so that two solutions with the same $\lambda$ differ only through $\beta$. We find that the flow to $b$ has the smaller $\operatorname{Re}I_E$ for $\theta<143.6^\circ$, and the flow to $\phi_+$ for $\theta>143.7^\circ$. Therefore, for $143.7^\circ<\theta<152.4^\circ$, the flow to $\phi_+$ satisfies \eqref{eq:allowable} and has the larger weight $|e^{-I_E}|$ than the flow to $b$, while for $152.5^\circ<\theta<159.7^\circ$ there is no flow to $b$. The thick flow in figure~\ref{fig:flow} lies in the first range.

\paragraph{Toward the collision}~\par

The example above has $\kappa\epsilon=3.59$, while the pairs considered in sections~\ref{sec:interface_holo} and~\ref{sec:wormholes} are close to their collision, i.e. $\kappa\epsilon\ll1$. Let us therefore bring the coefficient of $\phi^3$ in \eqref{eq:Vgc} toward its value at the merger, $-0.0345986884$, as shown in table~\ref{tab:collision}.

\begin{table}[ht]
    \centering
    \begin{tabular}{lccc}
        \hline
        coefficient of $\phi^3$ & $\kappa\epsilon$ & factor \eqref{eq:pitch} & \eqref{eq:allowable} holds for\\
        \hline
        $-0.0346$ & $3.59$ & $97$ & $129.5^\circ<\theta<152.4^\circ$\\
        $-0.034598813$ & $1.1$ & $13$ & $129.5^\circ<\theta<152.2^\circ$\\
        $-0.034598738$ & $0.70$ & $6.8$ & $135.0^\circ<\theta<152.2^\circ$\\
        $-0.034598701$ & $0.35$ & $3.0$ & no flow of the scan\\
        \hline
    \end{tabular}
    \caption{The potential \eqref{eq:Vgc} with the coefficient of $\phi^3$ brought toward its value at the merger. The first row is the example of appendix~\ref{app:potential}. The last column refers to the flows from the UV point to $\phi_+$ which stay in the upper half-plane.}
    \label{tab:collision}
\end{table}

In all of these cases, there is a flow from the UV point to $\phi_+$ which stays in the upper half-plane for $129.5^\circ<\theta<159.6^\circ$, and $L(A)\rightarrow L_+$ on all of these flows. The comparison with the flow to $b$ hardly changes either: in all of these cases, the flow to $\phi_+$ has the smaller $\operatorname{Re}I_E$ for $\theta>143.7^\circ$, as long as there is a flow to $b$. What changes is the condition \eqref{eq:allowable}. As $\kappa\epsilon$ decreases, the range of $\theta$ in which it holds first loses its lower part and then disappears. This can be understood as follows. Since $\phi-\phi_+\propto e^{(\Delta_+-2)A}$ and $\Delta_+$ is complex, a flow circles $\phi_+$ infinitely many times, and $|\phi-\phi_+|$ decreases by the factor
\begin{align}
    \exp\left[\frac{2\pi\operatorname{Re}(\Delta_+-2)}{|\operatorname{Im}(\Delta_+-2)|}\right]
    \label{eq:pitch}
\end{align}
per turn. Close to the collision, $\Delta_+-2\simeq-i\kappa\epsilon$ is almost imaginary and this factor tends to one. A flow then goes around $\phi_+$ at a distance of order $\epsilon$ or larger before it comes close to it, and on such a turn $L(A)^2$ crosses the negative real axis.

Therefore, in this family of potentials, the flows to a pair close to its collision exist and satisfy the rule \eqref{eq:rule} at both ends, while \eqref{eq:allowable} does not hold at every $A$. This is consistent with section~\ref{sec:hypothesis}, where \eqref{eq:allowable} is not required along the entire flow.

\subsection{Flows to a real critical point with \texorpdfstring{$V>0$}{V>0}}
\label{app:realdS}

A flow with real $\phi$ and real $r$ cannot end on a real critical point with $V>0$, since the last equation in \eqref{eq:dweom} requires $V\leq\frac12\phi'^2$, while $\phi'\rightarrow0$ at the end of the flow. A flow with a complex coupling can, as we now show in the example.

\begin{figure}[!htb]
    \centering
    \includegraphics[width=\textwidth]{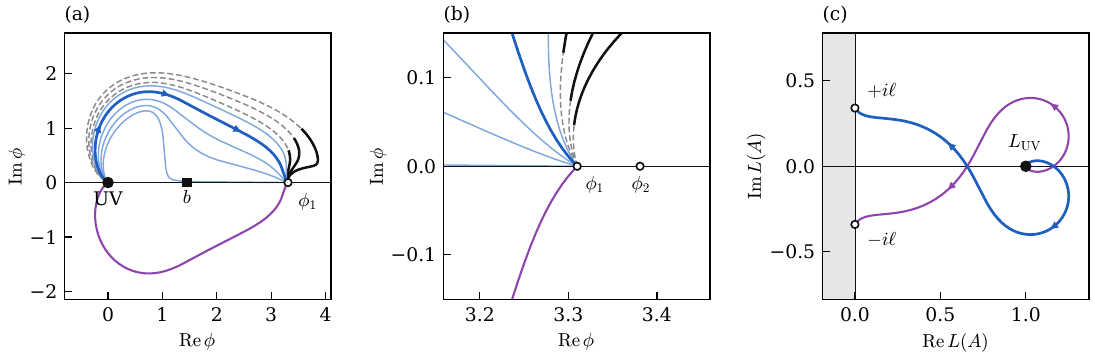}
    \caption{Holographic RG flows from a real AdS$_3$ critical point to a real critical point with $V>0$, for the potential \eqref{eq:Vgc} with the coefficient of $\phi^3$ replaced by $-0.0345974$. (a) Flows in the complex $\phi$-plane from the UV point $\phi=0$ to $\phi_1=3.310$. The thick curve has $\arg\lambda=148.0^\circ$, and arrows point toward the IR. On it and on the thin solid curves ($\arg\lambda$ between $129.6^\circ$ and $152.0^\circ$), $L(A)^2$ is not real and negative at any finite $A$. On the dashed curves ($\arg\lambda$ between $154.0^\circ$ and $159.6^\circ$) it crosses the negative real axis twice, and $\operatorname{Re}L(A)<0$ on the parts drawn in black. The purple curve is the complex conjugate of the thick one. It has the coupling $\lambda^*$ and ends on the same point. The square marks the real AdS$_3$ critical point $b$. (b) Enlargement of the region around $\phi_1$ and $\phi_2$. (c) $L(A)$ along the thick flow, from $L_{\rm UV}=1$ to $+i\ell$, and along its complex conjugate, from $L_{\rm UV}=1$ to $-i\ell$, with $\ell=0.3407$. The region $\operatorname{Re}L<0$ is shaded.}
    \label{fig:realdS}
\end{figure}

When the coefficient of $\phi^3$ in \eqref{eq:Vgc} is raised above its value at the merger, the complex pair is replaced by two real critical points with $V>0$. For the coefficient $-0.0345974$, which lies about as far above the merger as $-0.0346$ lies below it, the two points are $\phi_1=3.3100$, with $V=17.2336$ and $\Delta=3.672$, and $\phi_2=3.3810$, with $V=17.1813$ and $\Delta=1\pm2.735\,i$. Since $\Delta>2$ at $\phi_1$, the flows that are regular in the IR can end on this point. We find that for $129.5^\circ<\theta<159.6^\circ$ there is a flow from the UV point to $\phi_1$ which stays in the upper half-plane, as shown in figure~\ref{fig:realdS}. On all of these flows,
\begin{align}
    L(A)\rightarrow+i\,\ell,\qquad \ell=\sqrt{2/V(\phi_1)}=0.3407\,L_{\rm UV},
    \label{eq:realdSend}
\end{align}
in the IR, and for $\theta<152.0^\circ$, $L(A)^2$ is not real and negative at any finite $A$. Their complex conjugates have the couplings $\lambda^*$ and end on the same point $\phi_1$ with $L(A)\rightarrow-i\,\ell$.

\section{Wormholes in general dimensions}
\label{app:generald}

In this appendix, we record how the results of section~\ref{sec:interface_holo} and section~\ref{sec:wormholes} generalize to $(d+1)$-dimensional gravity with $d\geq2$. We present the setup and the results at the leading order in $\epsilon$, without the derivation. We will see that the results depend not only on the curvature of the slices but also on the parity of $d$.

Let us consider the action \eqref{eq:action} in $d+1$ dimensions, i.e. with $d^3x$ replaced by $d^{d+1}x$. The discussions in section~\ref{sec:complexcp} go through with the following changes. At a critical point $\phi_c$, 
\begin{align}
    L=\sqrt{-\frac{d(d-1)}{V(\phi_c)}}\,,\qquad \Delta(\Delta-d)=m^2L^2=-\frac{d(d-1)\,V''(\phi_c)}{V(\phi_c)}\,,
\end{align}
with the same choice of branch as in \eqref{eq:rule}. For a complex conjugate pair close to its collision, \eqref{eq:merger} holds as it stands, and
\begin{align}
    V(\phi_\pm)\simeq\frac{d(d-1)}{\ell^2}\,(1\pm i\,\delta),\qquad \delta\simeq\frac{\kappa\,\epsilon^3}{3}\,,\qquad
    \Delta_\pm\simeq d\mp i\,(d-1)\,\kappa\,\epsilon,
    \label{eq:pmd}
\end{align}
with $\ell^2\simeq d(d-1)/V(\phi_m)$ and $\kappa=V'''_m/V(\phi_m)$. We consider the regime $|\operatorname{Im}\Delta_\pm|\simeq(d-1)\kappa\,\epsilon\ll1$, and take $\kappa>0$ without loss of generality.

We take the slices as in \eqref{eq:kslices}, where $\Sigma$ is now a $d$-dimensional space with constant curvature $k$, i.e. $\mathbb{H}^d$, $\mathbb{R}^d$ or $\mathbb{S}^d$ for $k=-1,0,+1$. As in section~\ref{sec:wormhyp}, $\mathbb{H}^d$ and $\mathbb{R}^d$ can be replaced by their closed quotients without changing anything below. The EOM are
\begin{gather}
    \ddot\phi+d\,\dot A\,\dot\phi+V'(\phi)=0,\nonumber\\
    \dot A^2=-k\,e^{-2A}+\frac{1}{d(d-1)}\left[\frac{\dot\phi^2}{2}+V(\phi)\right],\qquad
    \ddot A=k\,e^{-2A}-\frac{\dot\phi^2}{2(d-1)}\,,
    \label{eq:eomd}
\end{gather}
At the two ends, where $A\rightarrow+\infty$ with real $A$, we impose
\begin{align}
    ds^2\simeq L_\pm^2\,dA^2+e^{2A}\,ds^2_{\Sigma},\qquad
    \phi-\phi_\pm\simeq J_\pm\,e^{(\Delta_\pm-d)A}+C_\pm\,e^{-\Delta_\pm A},\qquad J_+=J_-=0,
    \label{eq:endsd}
\end{align}
and we require the symmetry \eqref{eq:symt}. At $\epsilon\rightarrow0$, the EOM are solved by $\phi=\phi_m$ and
\begin{align}
    e^{A(t)}=\ell\,\sinh\frac{t}{\ell}\ \ (k=-1),\qquad
    e^{A(t)}=e^{\pm t/\ell}\ \ (k=0),\qquad
    e^{A(t)}=\ell\,\cosh\frac{t}{\ell}\ \ (k=+1),
    \label{eq:dSd}
\end{align}
which for real $t$ are dS$_{d+1}$ of radius $\ell$ in the hyperbolic, flat and global slicings~\cite{SSV01}. For $k=\pm1$ and small $\epsilon$, we find wormholes which stay close to these solutions. In the following, we give their scalar field at the leading order in $\epsilon$, where the metric is still given by \eqref{eq:dSd}. The correction to the metric is given in appendix~\ref{app:generalcosmo}.

For $k=0$, the arguments of section~\ref{sec:wormflat} apply to any $d$ without change, and hence a wormhole with flat slices cannot stay close to the collision point. Therefore, we only summarize the results for $k=\pm 1 $ cases.

\subsection{Hyperbolic slices}
\label{app:generalhyp}

For $k=-1$, the setup is the same as in section~\ref{sec:twoends}: the real section is $t>0$, the branch point is at $t=0$, and the contour is \eqref{eq:curve}. Let us introduce
\begin{align}
    B_d\equiv\int_{-\infty}^{\infty}\frac{dy}{\cosh^{d}y}=\frac{\sqrt\pi\;\Gamma(d/2)}{\Gamma((d+1)/2)}\,.
    \label{eq:Bd}
\end{align}
For even $d$, we find two solutions,
\begin{align}
    \phi(t)\simeq a+\xi_{\rm f}\left[1-\frac{(-1)^{d/2}}{B_d}\int_{t/\ell}^{\infty}\frac{dy}{\sinh^{d}y}\right],\qquad
    \xi_{\rm f}=\pm2\sqrt{\frac{\epsilon}{\pi\,(d-1)\,\kappa}}\,,
    \label{eq:hypeven}
\end{align}
where the integral is continued from $t>0$ along the contour. The square bracket tends to $1$ at $t\rightarrow+\infty$, and it vanishes as $e^{-dA}\simeq e^{-\Delta_\pm A}$ at the two ends, which is \eqref{eq:endsd} with $J_\pm=0$ at this order. For $d=2$, it is $(1-e^{-2t/\ell})^{-1}$, and \eqref{eq:hypeven} reproduces the leading terms of \eqref{eq:twoendsphi} and \eqref{eq:twoends2}. For odd $d$, we find a single solution, which is linear in $\epsilon$,
\begin{align}
    \phi(t)\simeq a+\frac{(-1)^{\frac{d-1}{2}}\,\epsilon}{B_d}\int_{t/\ell}^{\infty}\frac{dy}{\sinh^{d}y}\,,
    \label{eq:hypodd}
\end{align}
e.g. $\phi\simeq a-\frac{\epsilon}{\pi}\,[\cosh(t/\ell)/\sinh^2(t/\ell)+\log\tanh(t/2\ell)]$ in 4D gravity, i.e. for $d=3$. The integral in \eqref{eq:hypodd} vanishes at $t\rightarrow+\infty$, and it tends to $\pm i\,(-1)^{\frac{d-1}{2}}B_d$ at the end at $\phi_\pm$, up to a term proportional to $e^{-dA}$, so that $\phi\rightarrow a\pm i\epsilon$ with $J_\pm=0$ there. In both cases, the scalar field comes to rest at $\phi\simeq a+\xi_{\rm f}$ at $t\gg\ell$ on the real section, with $\xi_{\rm f}=0$ for odd $d$.

Note that the parity of $d$ enters through the branch point $t=0$. For odd $d$, the integrand in \eqref{eq:hypodd} has a pole with a nonvanishing residue there, so that the integral takes different values at the two ends, and the difference $\phi_+-\phi_-=2i\epsilon$ arises already at the first order in the scalar field. For even $d$, the residue vanishes, and \eqref{eq:hypeven} takes the same value $a$ at the two ends. The difference $2i\epsilon$ then arises at the second order in the scalar field, which fixes $\xi_{\rm f}$ up to its sign. This is why the scalar field is of $O(\sqrt\epsilon)$ and there are two solutions, as in $d=2$.

\subsection{Spherical slices}
\label{app:generalsphere}

For $k=+1$, the setup is the same as in section~\ref{sec:wormsphere}: the real section is the whole real axis, the branch points are at $t=\pm i\pi\ell/2$, and the contour approaches the lines $\operatorname{Im}t=\mp2\pi\ell$, on which $A$ is real. We find two solutions for every $d$,
\begin{align}
    \phi(t)&\simeq a+\xi_{\rm f}\left[1-\frac{(-1)^{d}}{B_d}\int_{t/\ell}^{\infty}\frac{dy}{\cosh^{d}y}\right],\nonumber\\
    \xi_{\rm f}&=\pm\sqrt{\frac{2\,\epsilon}{\pi\,(d-1)\,\kappa}}\quad(d\ \text{even}),\qquad\qquad
    \xi_{\rm f}=\pm\sqrt{\frac{2\,\epsilon}{3\pi\,(d-1)\,\kappa}}\quad(d\ \text{odd}),
    \label{eq:sphered}
\end{align}
where the integral is continued from the real axis along the contour. For $d=2$, the square bracket is $(1+e^{-2t/\ell})^{-1}$, and \eqref{eq:sphered} reproduces the leading term of \eqref{eq:sphere}. As in \eqref{eq:hypeven}, the square bracket vanishes as $e^{-dA}$ at the two ends, and $\xi_{\rm f}$ is fixed at the second order in the scalar field. This holds for odd $d$ as well, since the contour now goes around two branch points, at which the residues of the integrand are opposite. On the real axis, the square bracket tends to $1$ at $t\rightarrow+\infty$ and to $1-(-1)^{d}$ at $t\rightarrow-\infty$. Therefore, the scalar field is at rest at $\phi\simeq a+\xi_{\rm f}$ at $t\gg\ell$ and at $\phi\simeq a+\xi_{\rm p}$ at $t\ll-\ell$, where $\xi_{\rm p}=0$ for even $d$ and $\xi_{\rm p}=2\,\xi_{\rm f}$ for odd $d$.

\subsection{Lorentzian continuations}
\label{app:generalcosmo}

Before turning to the Lorentzian continuations, let us see how the metric is corrected. The solutions above have $\dot\phi\simeq D\,\ell^{\,d-1}e^{-dA}$ with a constant $D$, where $D^2=\xi_{\rm f}^2/B_d^2$ for \eqref{eq:hypeven} and \eqref{eq:sphered}, and $D^2=\epsilon^2/B_d^2$ for \eqref{eq:hypodd}. Plugging this into the second equation in \eqref{eq:eomd}, we get
\begin{align}
    \dot A^2\simeq\frac{1}{\ell^2}-k\,e^{-2A}+\frac{D^2}{2d(d-1)\,\ell^2}\left(\ell\,e^{-A}\right)^{2d},
    \label{eq:friedmannd}
\end{align}
up to terms of the third order in the scalar field. This is nothing but the Friedmann equation with a positive cosmological constant and a free massless scalar field, and for $d=2$ it is solved by \eqref{eq:twoends} and \eqref{eq:spheremetric} at this order. Therefore, away from the branch points, the metric is \eqref{eq:dSd} up to a relative correction of $O(D^2)$, which is of $O(\epsilon/\kappa)$ in general and of $O(\epsilon^2)$ for hyperbolic slices with odd $d$. For spherical slices, the bounce is at $e^{A}\simeq\ell\,[1-D^2/4d(d-1)]$. For hyperbolic slices, the last term in \eqref{eq:friedmannd} dominates close to $t=0$, and the universe starts from a big bang at $t=t_0$ with $t_0/\ell=O(|D|^{1/(d-1)})$, where $e^{A}\propto(t-t_0)^{1/d}$.

Let us turn to the Lorentzian continuations. As in section~\ref{sec:inflation}, once the scalar field has come to rest at a real $a+\xi$ in a region where $e^{2A}\rightarrow+\infty$, the term $V'$ in \eqref{eq:eomd} makes it roll slowly according to
\begin{align}
    \frac{d\phi}{dA}\simeq-(d-1)\,\frac{V'(\phi)}{V(\phi)}\simeq-\frac{(d-1)\,\kappa}{2}\left[(\phi-a)^2+\epsilon^2\right],
    \label{eq:slowrolld}
\end{align}
which generalizes \eqref{eq:slowroll}. In an expanding universe, the scalar field rolls down from $a+\xi$ and the universe inflates for
\begin{align}
    N(\xi)\simeq\frac{2}{(d-1)\,\kappa}\int_{-\infty}^{\xi}\frac{dx}{x^2+\epsilon^2}
    =\frac{2}{|\operatorname{Im}\Delta_\pm|}\left[\frac{\pi}{2}+\arctan\frac{\xi}{\epsilon}\right]
    \label{eq:Nxi}
\end{align}
$e$-folds, i.e. $N\simeq2\pi/|\operatorname{Im}\Delta_\pm|-2/((d-1)\kappa\,\xi)$ for $\xi\gg\epsilon$, which generalizes \eqref{eq:efolds},\footnote{For $d=3$, its leading term coincides with the number of $e$-folds of inflection point inflation given in \cite{BDKM07}.} $N\simeq\pi/|\operatorname{Im}\Delta_\pm|$ for $\xi=0$, and $N\simeq2/((d-1)\kappa\,|\xi|)$ for $\xi\ll-\epsilon$. In a contracting universe, the same holds with the direction of time reversed: the scalar field arrives at rest at $a+\xi$ after $N(\xi)$ $e$-folds of contraction.

For hyperbolic slices, the universe starts from a big bang near $t=0$ and inflates for $N(\xi_{\rm f})$ $e$-folds, i.e. $2\pi/|\operatorname{Im}\Delta_\pm|-\sqrt{\pi/|\operatorname{Im}\Delta_\pm|}$ or $\sqrt{\pi/|\operatorname{Im}\Delta_\pm|}$ for even $d$, and $\pi/|\operatorname{Im}\Delta_\pm|$ for odd $d$. For spherical slices, the Lorentzian continuation is a closed universe which contracts, bounces at $e^{A}\simeq\ell$ and expands. The scalar field arrives at rest at $a+\xi_{\rm p}$ after $N(\xi_{\rm p})$ $e$-folds of contraction, and after the bounce the universe inflates for $N(\xi_{\rm f})$ $e$-folds. For even $d$, this is the behavior found in section~\ref{sec:wormsphere}. For odd $d$ and the upper sign, the scalar field crosses the region between $\phi_+$ and $\phi_-$ twice, upward before the bounce and downward after it, while for the lower sign it stays below the collision point. As in section~\ref{sec:wormsphere}, we have chosen the direction of time such that the two ends lie at $\operatorname{Re}t\rightarrow-\infty$. The opposite choice describes the same solutions, with the contraction and the inflation exchanged.

\section{On-shell actions of the wormholes}
\label{app:actions}

In this appendix, we derive the on-shell actions \eqref{eq:actiont1} and \eqref{eq:actionsphere} of the wormholes studied in sections~\ref{sec:wormhyp} and~\ref{sec:wormsphere}.

Let $\Sigma$ be a closed surface with constant curvature $k=\mp1$. For hyperbolic surfaces $\Sigma_g$,  ${\rm Area}(\Sigma)=4\pi(g-1)$. For sphere $\mathbb{S}^2$, ${\rm Area}(\Sigma)=4\pi$. The wormholes take the form $ds^2=-dt^2+e^{2A(t)}\,ds^2_{\Sigma}$ and $\phi=\phi(t)$, and solve the EOM
\begin{align}
\ddot\phi+2\dot A\,\dot\phi+V'(\phi)=0,
\qquad
\dot A^2=-k\,e^{-2A}+\frac{\dot\phi^2}{4}+\frac{V(\phi)}{2}\,,
\qquad
\ddot A=k\,e^{-2A}-\frac{\dot\phi^2}{2}\,.
\label{eq:openeomC}
\end{align}
They satisfy $A(t^*)=A(t)^*$ and $\phi(t^*)=\phi(t)^*$, and are considered on a contour which is symmetric under $t\rightarrow t^*$ and whose two ends lie at $\operatorname{Re}t\rightarrow-\infty$. At the end at $\phi_\pm$, we have $A\rightarrow+\infty$ with real $A$ and
\begin{align}
    ds^2\simeq L_\pm^2\,dA^2+e^{2A}\,ds^2_{\Sigma},\qquad \phi-\phi_\pm\propto e^{-\Delta_\pm A},
    \label{eq:endsC}
\end{align}
where $L_\pm=\sqrt{-2/V(\phi_\pm)}$ with $\operatorname{Re}L_\pm>0$, and $\Delta_\pm\simeq2$. We cut off the contour at $A=A_{\rm cutoff}$ at the two ends. We denote $t=t_{\rm cutoff}$ at the end at $\phi_+$ and at $t=t_{\rm cutoff}^*$ at the end at $\phi_-$. The action \eqref{eq:action} is then
\begin{align}
    I_E=-\frac{1}{16\pi G_N}\int d^3x\,\sqrt{g}\left[R-\frac12(\partial\phi)^2-V(\phi)\right]-\frac{1}{8\pi G_N}\sum_{\pm}\int d^2x\,\sqrt{h}\left(K-\frac{1}{L_\pm}\right),
    \label{eq:actionC}
\end{align}
where the second term is $I_\partial$, i.e. the Gibbons--Hawking term and the counterterm at the two cutoff surfaces. The counterterms for the scalar field vanish when the cutoff is removed, since there is no source in \eqref{eq:endsC}.

\paragraph{On-shell action}~\par
The trace of the Einstein equation gives $R=\frac12(\partial\phi)^2+3V$, so that the Lagrangian in \eqref{eq:actionC} is $2V$ on shell. On the contour, the measure $d^3x\,\sqrt g$ integrated over $\Sigma$ is $\pm i\,{\rm Area}(\Sigma)\,e^{2A}\,dt$, with a sign common to the whole contour. At the end at $\phi_+$, it has to be $L_+\,{\rm Area}(\Sigma)\,e^{2A}\,dA$ by \eqref{eq:endsC}, while \eqref{eq:openeomC} gives $\dot A\rightarrow-i/L_+\simeq-1/\ell$, since $A$ grows toward $\operatorname{Re}t\rightarrow-\infty$. Therefore, we need to take the lower sign. Since \eqref{eq:openeomC} also gives $d(e^{2A}\dot A)/dt=e^{2A}(2\dot A^2+\ddot A)=-k+e^{2A}\,V$, the bulk action is
\begin{align}
    -\frac{1}{8\pi G_N}\int d^3x\,\sqrt g\,V
    &=\frac{i\,{\rm Area}(\Sigma)}{8\pi G_N}\,\Big[\,e^{2A}\dot A+k\,t\,\Big]_{t_{\rm cutoff}^*}^{t_{\rm cutoff}}\nonumber\\
    &=-\frac{{\rm Area}(\Sigma)}{4\pi G_N}\left[k\operatorname{Im}t_{\rm cutoff}+e^{2A_{\rm cutoff}}\operatorname{Im}\dot A(t_{\rm cutoff})\right],
    \label{eq:bulkaction}
\end{align}
where we used $\dot A(t^*)=\dot A(t)^*$. At the cutoff surface at the end at $\phi_+$, we have $\int d^2x\,\sqrt h={\rm Area}(\Sigma)\,e^{2A_{\rm cutoff}}$ and $K=2i\,\dot A(t_{\rm cutoff})$, since the proper distance along the outward normal is $(-i/\dot A)\,dA$. The end at $\phi_-$ gives the complex conjugate, and hence
\begin{align}
    I_\partial=\frac{{\rm Area}(\Sigma)}{4\pi G_N}\;e^{2A_{\rm cutoff}}\left[2\operatorname{Im}\dot A(t_{\rm cutoff})+\operatorname{Re}\frac{1}{L_+}\right].
    \label{eq:Iboundary}
\end{align}
Near the end at $\phi_+$, the scalar field is negligible in \eqref{eq:openeomC}, which gives $\dot A\simeq-i/L_+-(i/2)\,k\,L_+\,e^{-2A}$. Therefore, the terms proportional to $e^{2A_{\rm cutoff}}$ cancel between \eqref{eq:bulkaction} and \eqref{eq:Iboundary}, and we get
\begin{align}
    I_E=-\frac{k\,{\rm Area}(\Sigma)}{4\pi G_N}\left[\operatorname{Im}t_{\rm cutoff}+\frac12\operatorname{Re}L_+\right],
    \label{eq:actiontcut}
\end{align}
up to terms which vanish when the cutoff is removed. The prefactor is $(g-1)/G_N$ for $\Sigma_g$ and $-1/G_N$ for $\mathbb{S}^2$.

\paragraph{Dependence on the cutoff}~\par
Since $\dot A\rightarrow-i/L_+$ at the end at $\phi_+$, we have $dt=i\,L_+\,dA$ there, and hence $\operatorname{Im}t_{\rm cutoff}=\operatorname{Re}L_+\,A_{\rm cutoff}+\tau$, where $\tau$ is independent of $A_{\rm cutoff}$. With $c_\pm=3L_\pm/2G_N$, the first term contributes
\begin{align}
    -\frac{k\,{\rm Area}(\Sigma)}{4\pi G_N}\,\operatorname{Re}L_+\,A_{\rm cutoff}=\frac{c_++c_-}{3}\,(g-1)\,A_{\rm cutoff}
    \label{eq:anomalyC}
\end{align}
to \eqref{eq:actiontcut}, with $g=0$ for $\mathbb{S}^2$. Since $\operatorname{Re}L_+=\ell\,\delta/2\simeq\kappa\,\epsilon^3\ell/6$ by \eqref{eq:Lpm} and \eqref{eq:Vpm}, the term $\frac12\operatorname{Re}L_+$ in \eqref{eq:actiontcut} is negligible. At $\epsilon\rightarrow0$, the solutions are $e^{A}=\ell\,\sinh(t/\ell)$ for $\Sigma_g$ and $e^{A}=\ell\,\cosh(t/\ell)$ for $\mathbb{S}^2$, and the end at $\phi_+$ approaches the line $\operatorname{Im}t=-\pi\ell$ and the line $\operatorname{Im}t=-2\pi\ell$, respectively, on which $A\simeq\log(\ell/2)-\operatorname{Re}t/\ell$ is real. Therefore, $\tau\rightarrow-\pi\ell$ for $\Sigma_g$ and $\tau\rightarrow-2\pi\ell$ for $\mathbb{S}^2$.

\paragraph{Third order in the scalar field}~\par
The last term in \eqref{eq:actiont1} and \eqref{eq:actionsphere} comes from the correction to $\tau$ at the third order in the amplitude of the scalar field. Let us write the leading term of \eqref{eq:twoendsphi}, \eqref{eq:twoends2} and \eqref{eq:sphere} as
\begin{align}
    \phi-a\simeq\xi\left(1+k\,e^{-2t/\ell}\right)^{-1},\qquad \xi=\pm2\sqrt{\frac{\epsilon}{\pi\kappa}}\quad(\Sigma_g),\qquad \xi=\pm2\sqrt{\frac{\epsilon}{2\pi\kappa}}\quad(\mathbb{S}^2),
    \label{eq:xiC}
\end{align}
where the upper sign is for \eqref{eq:twoendsphi} and for the upper sign in \eqref{eq:sphere}. Since $e^{2A}\dot A=\frac12\,d(e^{2A})/dt$, the identity used for \eqref{eq:bulkaction} is a linear equation for $e^{2A}$,
\begin{align}
    \frac{d^2}{dt^2}\,e^{2A}=-2k+2\,e^{2A}\,V(\phi),\qquad V(\phi)\simeq\frac{2}{\ell^2}\left[1+\frac{\kappa}{6}\,(\phi-a)^3\right],
    \label{eq:e2Aeq}
\end{align}
where the potential follows from \eqref{eq:merger} and \eqref{eq:Vpm}. We also dropped the subleading terms. Let $\ell^2\,\xi^3\,b_3(t)$ be the third-order term of $e^{2A}$. Then \eqref{eq:e2Aeq} gives
\begin{align}
    \ell^2\,\ddot b_3-4\,b_3=\frac{\kappa}{6}\,\frac{e^{4t/\ell}}{e^{2t/\ell}+k}\,,\qquad
    b_3=\frac{\kappa}{24}\,\sinh\frac{2t}{\ell}\,\log\left(e^{2t/\ell}+k\right)+\cdots,
    \label{eq:b3eq}
\end{align}
where the dots, as well as the second-order term in \eqref{eq:twoends} and \eqref{eq:spheremetric}, shift $A$ at the two ends only by a real constant. The logarithm is the same as the one in \eqref{eq:twoendsphi} and \eqref{eq:sphere}. At the end at $\phi_+$, it tends to $-i\pi$ for $\Sigma_g$ and to $-2\pi i$ for $\mathbb{S}^2$, while $\sinh(2t/\ell)$ is $-2$ times the leading term of $e^{2A}/\ell^2$. Therefore, $A$ is shifted there by $i\pi\kappa\,\xi^3/24$ and by $i\pi\kappa\,\xi^3/12$, respectively. For $A=A_{\rm cutoff}$ to stay real, $t_{\rm cutoff}$ is shifted accordingly, and we get
\begin{align}
    \tau\simeq-\pi\ell\pm\frac{\pi\kappa\,\ell}{3}\left(\frac{\epsilon}{\pi\kappa}\right)^{3/2}\quad(\Sigma_g),\qquad\qquad
    \tau\simeq-2\pi\ell\pm\frac{\pi\kappa\,\ell}{12}\left(\frac{2\,\epsilon}{\pi\kappa}\right)^{3/2}\quad(\mathbb{S}^2).
    \label{eq:tauC}
\end{align}
Plugging this and \eqref{eq:anomalyC} into \eqref{eq:actiontcut}, we get \eqref{eq:actiont1} and \eqref{eq:actionsphere}.

\bibliographystyle{jhep}
\bibliography{dS_complexCFT}

\end{document}